\documentclass{article}

\usepackage[T1]{fontenc}
\usepackage[utf8]{inputenc}
\usepackage{amsmath}
\usepackage{amsthm}
\usepackage{amssymb}
\usepackage{mathtools}
\usepackage{xcolor}
\usepackage[
    colorlinks=true,
    linkcolor=blue,
    citecolor=blue,
    urlcolor=blue
]{hyperref}
\usepackage[a4paper, total={5in, 8in}]{geometry}
\usepackage{changes}
\definechangesauthor[name={Ariel}, color=blue]{AB}
\usepackage{authblk}

\title{Probabilistic, Quantum, and Counter Automata Cannot Beat Deterministic Automata at Predicting Sequences}
\author[1]{Santiago Cifuentes}
\author[1]{Santiago Figueira}
\author[1,2]{Ariel Bendersky}
\author[1]{Martín Moroni}
\affil[1]{Instituto de Ciencias de la Computación (ICC),
CONICET-Universidad de Buenos Aires, Buenos Aires, Argentina}
\affil[2]{Departamento de Computación, Facultad de Ciencias Exactas y Naturales,
Universidad de Buenos Aires, Buenos Aires, Argentina}
\date{December 2026}

\newcommand{\N}{\mathbb{N}}
\newcommand{\bits}{\{0,1\}}
\newcommand{\states}[1]{[#1]}
\newcommand{\DeltaSet}[1]{\Delta(#1)}
\newcommand{\markovStrategy}{\mathcal{M}}
\newcommand{\misses}{\operatorname{miss}}
\newcommand{\allMarkovStrategies}{\mathbb{M}}
\newcommand{\automata}{\mathcal{A}}
\newcommand{\allAutomata}{\mathbb{A}}
\newcommand{\probAutomata}{\mathcal{P}}
\newcommand{\allProbAutomata}{\mathbb{P}}
\newcommand{\quantumAutomata}{\mathcal{Q}}
\newcommand{\allStackAutomata}{\mathbb{PD}}
\newcommand{\hilbert}{\mathcal{H}}

\newcommand{\E}{\mathbb{E}}
\newcommand{\Prob}{\Pr{}}
\newcommand{\Risk}{\mathsf{R}}

\newcommand{\KL}{D_{\mathrm{KL}}}
\newcommand{\Ber}{\operatorname{Ber}}
\newcommand{\Dens}{\mathsf{D}}
\newcommand{\Tr}{\operatorname{Tr}}
\newcommand{\qRisk}{\Risk_{\mathrm q}}
\newcommand{\1}{\mathbf{1}}

\newcommand{\markovStrategyName}{\mathrm{M}}
\newcommand{\finiteStateStrategyName}{\mathrm{FS}}
\newcommand{\probFiniteStateStrategyName}{\mathrm{PFS}}
\newcommand{\counterFiniteStateStrategyName}{\mathrm{CFS}}
\newcommand{\quantumStrategyName}{\mathrm{Q}}
\newcommand{\stackAutomataStrategyName}{\mathrm{PD}}

\newtheorem{theorem}{Theorem}
\newtheorem{corollary}{Corollary}
\newtheorem{definition}{Definition}
\newtheorem{lemma}{Lemma}
\newtheorem{proposition}{Proposition}

\begin{document}

\maketitle

\begin{abstract}
We study the predictability of individual binary sequences by several extensions of deterministic finite automata, including probabilistic automata, finite-dimensional quantum predictors, automata with counters, and pushdown automata. We show that probabilistic and quantum predictors, as well as deterministic automata equipped with any fixed number of counters, have the same asymptotic predictability as deterministic finite-state predictors on every binary sequence. Our proofs extend an information-theoretic argument of Feder et al. and rely on a common principle: the advantage of a predictor over an optimal Markov predictor can be bounded in terms of the information its memory provides about a prediction window of length $k$. In particular, this advantage vanishes asymptotically when the relevant information grows as $o(k)$. This condition holds for probabilistic and finite-dimensional quantum predictors, whose relevant information is bounded, and for counter automata, where it grows logarithmically. In contrast, we show that pushdown predictors can be strictly more powerful: we construct a binary sequence with finite-state predictability $1/4$ for which a deterministic pushdown predictor achieves an upper asymptotic error rate of at most $1/8$.
\end{abstract}

\section{Introduction}\label{section:introduction}

An infinite sequence over a finite alphabet $A$ is
\emph{normal} if every finite word $w\in A^*$ occurs with limiting
frequency $|A|^{-|w|}$ in the sequence. This notion was introduced by Borel in 1909~\cite{borel1909probabilites} as a way to formalize
statistical randomness at the level of finite substrings. Since then, normality has been studied in fields such as number theory~\cite{champernowne1933construction,copeland1946note} and theoretical computer science~\cite{agafonov1968normal,becher2002example,schnorr1972endliche}.

During the second half of the twentieth century, normality was characterized using deterministic finite automata. Agafonov proved~\cite{agafonov1968normal} that a sequence is normal if and only if selecting
symbols according to any automaton that uses only
the preceding symbols to decide whether or not to select the next one produces another normal
sequence (assuming the selected subsequence is infinite).
Schnorr and Stimm established a gambling characterization:
a sequence is normal exactly when no deterministic finite-state
betting strategy can obtain unbounded capital on it when trying to predict the next digit~\cite{schnorr1972endliche}.

Recent work extends these selection and gambling characterizations to
probabilistic automata~\cite{bienvenu2026characterizing,bienvenu2025agafonov,lechine2024agafonov}, showing that adding randomness does not give finite automata the ability to compress or predict normal sequences. Other extensions of deterministic automata with more than constant memory have also been considered in the literature: for instance, Becher et al.~\cite{becher2015normality}
proved that automata equipped with any fixed number of counters cannot compress
normal sequences either.
Using a stack, however, allows automata to compress some normal
sequences~\cite{carton2024deterministic}, and in general pushdown automata can attain more capital than classical automata when gambling~\cite{doty2007pushdown}.

A different approach to studying the randomness of sequences arises from the \textit{prediction game}, in which a machine has to guess
the next symbol from each prefix (instead of betting capital), and is then evaluated by its error frequency. This
perspective was studied by Rauzy~\cite{rauzy1976nombres} and Feder et al.~\cite{feder2002universal}, and more recently by Becher et al.~\cite{becher2025rauzy}. In the binary case, normality is equivalent to finite-state unpredictability: a sequence is normal if and only if every deterministic finite-state predictor has asymptotic error frequency $1/2$ when trying to predict the sequence. 
More generally,
there are sharp quantitative bounds relating prediction error to block
entropy~\cite{becher2025rauzy}, and Feder et al.~\cite{feder2002universal} showed
that finite-state predictability coincides with the predictability
obtained from arbitrarily long but finite windows of past symbols.

In this paper, we study the predictability of sequences when deterministic
finite automata are extended in different ways: with probabilistic transitions, a finite-dimensional quantum memory,
counters, or a stack. Our main result is a generalization of a prior argument~\cite{feder2002universal} which
allows us to prove that deterministic finite-state predictors, probabilistic
finite-state predictors, finite-dimensional quantum predictors, and
deterministic predictors with any fixed number of counters all
have the same asymptotic predictability on every binary sequence. 

Our proofs are based on a common information-theoretic principle: the advantage of a predictor over an optimal Markov predictor can be bounded in terms of the information its memory provides about a prediction window of length $k$. In particular, this advantage vanishes asymptotically when the relevant information grows as $o(k)$. This applies to probabilistic and finite-dimensional quantum predictors, for which this information is bounded, and to counter predictors, for which it grows only logarithmically despite their unbounded memory.

By contrast, for the case of a stack we find a strict improvement: we construct a sequence with finite-state predictability
$1/4$ for which a single deterministic pushdown predictor has
upper asymptotic error rate of at most $1/8$.

The paper is organized as follows. Section~\ref{section:preliminaries}
introduces the prediction models and recalls the result by Feder et al.~\cite{feder2002universal}. Section~\ref{section:useful_lemmas} collects the information-theoretic
lemmas used throughout the proofs. Sections~\ref{section:probabilistic_automata},
\ref{section:counter_automata}, and~\ref{section:quantum_predictors} establish
the equality of predictability for probabilistic, counter, and quantum
automata, respectively. Section~\ref{section:stack_automata} presents the
pushdown separation, and Section~\ref{section:conclusion} concludes.
The Appendix contains the details of some proofs.

\section{Preliminaries}\label{section:preliminaries}

We write infinite binary sequences as
$X\in\bits^\omega$. Following Feder et al.~\cite{feder2002universal}, we first consider two
types of deterministic strategies for predicting $X$:

\begin{itemize}
    \item A \textit{$k$th-order Markov strategy} predicts the next bit from the last $k$
    observed bits.
    \item A \textit{finite-state strategy} predicts the next bit from the current state of a
    finite automaton driven by the observed bits.
\end{itemize}

More formally\footnote{For the rest of the paper we define $\N=\{0,1,2,\ldots\}$, $[S]=\{1,\ldots,S\}$ whenever $S \in \N$, and
$\Delta(E)$ as the set of probability distributions on a finite set $E$. Also, all logarithms are natural. For a finite word
$x=x_1\cdots x_n\in\bits^n$, we use the periodic extension $x_{t+n}=x_t$. If $a\leq b$, we write $x_a^b=(x_a,\ldots,x_b)$, and if $a>b$, the
block is empty. Thus $x_{t-k}^{t-1}$ denotes the $k$ symbols immediately preceding
$x_t$, with indices read modulo $n$.}, a $k$th-order Markov strategy is a map
$\markovStrategy:\bits^k\to\bits$. For $x\in\bits^n$, we define
\begin{equation*}
    \misses_{\markovStrategy}(x)
    =\frac1n\sum_{t=1}^n
        \1\!\left\{\markovStrategy(x_{t-k}^{t-1})\neq x_t\right\}
\end{equation*}

where $\1{}$ denotes the characteristic function. This is the fraction of times the strategy $\markovStrategy$ fails when predicting the bits of $x$.
Note that the first $k$ symbols of the sequence are predicted using information from the end of the word. We use this ``cyclic convention'' to simplify notation and because it allows us, as we will see later, to connect the optimal loss of a Markov predictor
with the entropy of the sequence. Also, since we consider finite prefixes $X_1^n$ of an infinite sequence $X$ when $n\to \infty$, the fraction $k/n$ of initial predictions is negligible.  

Let $\allMarkovStrategies_k$ be the set of all such maps and put
\begin{equation*}
    \pi^{\markovStrategyName}_k(x)=\min_{\markovStrategy\in\allMarkovStrategies_k}
        \misses_{\markovStrategy}(x).
\end{equation*}
This value is the minimum fraction of prediction errors that a $k$th-order Markov strategy can attain when trying to predict $x$. It can be computed from the frequencies of blocks of length $k+1$ in $x$: if
\begin{equation*}
    N_x(wb)=\left|\{1\leq t\leq n:x_{t-k}^{t-1}=w,\ x_t=b\}\right|
\end{equation*}
for $w\in\bits^k$ and $b\in\bits$, then
\begin{equation*}
    \pi^{\markovStrategyName}_k(x)=\frac1n\sum_{w\in\bits^k}\min\{N_x(w0),N_x(w1)\}.
\end{equation*}

We extend this to infinite sequences: for $X \in \{0,1\}^\omega$, define

\begin{equation*}
    \pi_k^{\markovStrategyName}(X)=\limsup_{n\to\infty}\pi_k^{\markovStrategyName}(X_1^n),
    \qquad
    \pi^{\markovStrategyName}(X)=\lim_{k\to\infty}\pi_k^{\markovStrategyName}(X).
\end{equation*}
The latter limit exists because $\pi^{\markovStrategyName}_{k+1}(X)\leq \pi_k^{\markovStrategyName}(X)$ for every $k\in \mathbb{N}$. Then, the \textit{Markov predictability} of a sequence $X \in \{0,1\}^\omega$ is precisely $\pi^{\markovStrategyName}(X)$.

A deterministic finite-state strategy with $S$ states is a pair
$\automata=(g,f)$, where
\begin{equation*}
    g:\states{S}\times\bits\to\states{S},
    \qquad
    f:\states{S}\to\bits.
\end{equation*}
The function $g$ is the \textit{transition} function, while $f$ is the \textit{prediction} function. After fixing some finite sequence $x \in \{0,1\}^n$, the state before reading $x_t$ (with $1 \leq t \leq n$) is denoted by $s_t$. We take $s_1=1$ and
$s_{t+1}=g(s_t,x_t)$. The normalized number of prediction errors for $\automata$ when trying to predict $x$ is
\begin{equation*}
    \misses_{\automata}(x)
    =\frac1n\sum_{t=1}^n\1\!\left\{f(s_t)\neq x_t\right\}.
\end{equation*}
For fixed $g$ and $x$, the best prediction map $f$ is the one that predicts, when in state $s$, the more frequent symbol following $s$.

Let $\allAutomata_S$ denote the set of deterministic $S$-state strategies and
set
\begin{align*}
    \pi^{\finiteStateStrategyName}_S(x)&=\min_{\automata\in\allAutomata_S}\misses_{\automata}(x),\\
    \pi^{\finiteStateStrategyName}_S(X)&=\limsup_{n\to\infty}\pi^{\finiteStateStrategyName}_S(X_1^n),\\
    \pi^{\finiteStateStrategyName}(X)&=\lim_{S\to\infty}\pi^{\finiteStateStrategyName}_S(X).
\end{align*}
Again, the limit in $S$ exists by monotonicity. The value $\pi^{\finiteStateStrategyName}(X)$ is the \textit{finite-state predictability} of $X$.

Feder et al.~\cite{feder2002universal} proved that, for every infinite sequence $X$,
\begin{equation*}
    \pi^{\markovStrategyName}(X)=\pi^{\finiteStateStrategyName}(X).
\end{equation*}
The result follows from the following observation relating $\pi_k^{\markovStrategyName}$ and $\pi^{\finiteStateStrategyName}_S$ for every finite $x$:
\begin{equation}\label{eq:feder_finite_estimate}
    \pi_k^{\markovStrategyName}(x)\leq \pi^{\finiteStateStrategyName}_S(x)+\sqrt{\frac{\log S}{2(k+1)}} + \frac{k}{2n}.
\end{equation}
The proof uses information-theoretic bounds on the performance of optimal
predictors. In Section~\ref{section:useful_lemmas}, we will describe and generalize these bounds so that we can apply them to more general computational models (such as automata with a finite-dimensional quantum memory).

\section{Useful lemmas}\label{section:useful_lemmas}

We recall some elementary facts from information theory that we will use throughout the rest of the paper.
For a finite-valued random variable $Z$ with probability mass function $P(z)$, its entropy is
\begin{equation*}
    H(Z)=-\sum_z P(z)\log P(z).
\end{equation*}
If $P$ and $Q$ are two probability distributions on the same finite set, their relative
entropy, or Kullback--Leibler divergence, is
\begin{equation*}
    \KL(P\|Q)=\sum_z P(z)\log\frac{P(z)}{Q(z)},
\end{equation*}
with the usual conventions $0\log(0/q)=0$ and $p\log(p/0)=+\infty$ for $p>0$.
For finite-valued random variables $A,B,C$, we write $P_A\otimes P_B$ for the
product distribution on the range of $(A,B)$, namely
\begin{equation*}
    (P_A\otimes P_B)(a,b)=P_A(a)P_B(b).
\end{equation*}
Thus $P_A\otimes P_B$ is the joint law that $A$ and $B$ would have if they were
independent. The mutual information and conditional mutual information are
\begin{align*}
    I(A;B)
    &=\KL\bigl(P_{A,B}\,\|\,P_A\otimes P_B\bigr),\\
    I(A;B\mid C)
    &=\sum_c P_C(c)\,
      \KL\bigl(P_{A,B\mid C=c}\,\|\,P_{A\mid C=c}\otimes P_{B\mid C=c}\bigr).
\end{align*}
Equivalently, one can define mutual information as
\begin{equation}\label{eq:conditional_mi_as_expected_kl}
    I(A;B\mid C)
    =\E_{B,C}\left[
        \KL\bigl(P_{A\mid B,C}\,\|\,P_{A\mid C}\bigr)
    \right].
\end{equation}
These are well-known identities; see Cover and Thomas~\cite{cover1999elements} for a standard reference.

If $B\in\bits$ and $Z$ is finite-valued, let
\begin{equation}\label{eq:bayes_risk_def}
    \Risk(B\mid Z)=\min_{\varphi}\Prob\{\varphi(Z)\neq B\},
\end{equation}
where the minimum ranges over all deterministic maps from the range of $Z$ to $\bits$.
Intuitively, this value is the minimum probability of error that a (deterministic) predictor can achieve when
trying to guess $B$ from $Z$. This expression has a closed-form representation.

\begin{lemma}\label{lem:bayes_rule}
    Let $B$ be a random variable taking values in $\{0,1\}$ and $Z$ be another random variable with finite domain. Then
    \begin{equation}\label{eq:bayes_risk_formula}
        \Risk(B\mid Z)
        =\E\left[\min\{\Prob(B=0\mid Z),\Prob(B=1\mid Z)\}\right].
    \end{equation}
\end{lemma}

\begin{proof}
    Condition on $Z=z$. If the predictor outputs $0$, the conditional error probability is
    $\Prob(B=1\mid Z=z)$, while if it outputs $1$, the conditional error probability is
    $\Prob(B=0\mid Z=z)$. The optimal prediction therefore incurs an error equal to the smaller
    of these two numbers. Averaging over $z$ gives \eqref{eq:bayes_risk_formula}.
\end{proof}

Note that the proof of the previous result also shows that the optimal predictor $\varphi$ can be assumed to be deterministic, since the optimal prediction for each $z$ is simply $B=0$ or $B=1$ according to whether $\Prob(B=0\mid Z=z) > \Prob(B=1\mid Z=z)$ or the other way around.

The following lemma is one of the key inequalities used in Feder et al.~\cite{feder2002universal}, which we express in more abstract terms.

\begin{lemma}\label{lem:risk_information}
    Let $B\in\bits$ and $U,V$ be finite-valued random variables. Then
    \begin{equation*}
        0\leq \Risk(B\mid U)-\Risk(B\mid U,V)
        \leq \sqrt{\frac12 I(B;V\mid U)}.
    \end{equation*}
\end{lemma}

\begin{proof}
    The left inequality is immediate from the definition of $\Risk$ at
    Eq.~\eqref{eq:bayes_risk_def}, since a predictor that sees both $U$ and $V$ may ignore $V$.
    For the upper bound, set
    \begin{equation*}
        p_U=\Prob(B=1\mid U),
        \qquad
        p_{U,V}=\Prob(B=1\mid U,V)
    \end{equation*}
    and consider the function $\ell(p)=\min\{p,1-p\}$. By Lemma~\ref{lem:bayes_rule}, and since $\ell$ is $1$-Lipschitz,
    \begin{align}
        \Risk(B\mid U)-\Risk(B\mid U,V)
        &=\E\bigl[\ell(p_U)\bigr]-\E\bigl[\ell(p_{U,V})\bigr] \notag\\
        &=\E\bigl[\ell(p_U)-\ell(p_{U,V})\bigr] \notag\\
        &\leq \E\bigl[|p_U-p_{U,V}|\bigr]. \label{eq:risk_lipschitz_step}
    \end{align}
    For Bernoulli distributions, $|p_U-p_{U,V}|$ is the total variation distance between
    $\Ber(p_{U,V})$ and $\Ber(p_U)$. Pinsker's inequality gives
    \begin{equation*}
        |p_U-p_{U,V}|
        \leq
        \sqrt{\frac12\KL\bigl(\Ber(p_{U,V})\,\|\,\Ber(p_U)\bigr)}.
    \end{equation*}
    Applying Jensen's inequality to
    the square-root function and then using
    Eq.~\eqref{eq:conditional_mi_as_expected_kl}, we obtain
    \begin{align}
        \E\bigl[|p_U-p_{U,V}|\bigr]
        &\leq
        \E\left[
            \sqrt{\frac12
            \KL\bigl(P_{B\mid U,V}\,\|\,P_{B\mid U}\bigr)}
        \right] \notag\\
        &\leq
        \sqrt{\frac12\,
        \E\left[
            \KL\bigl(P_{B\mid U,V}\,\|\,P_{B\mid U}\bigr)
        \right]} \notag\\
        &=
        \sqrt{\frac12
        \sum_{u,v}P_{U,V}(u,v)
        \sum_b P(b\mid u,v)
        \log\frac{P(b\mid u,v)}{P(b\mid u)}} \notag\\
        &=
        \sqrt{\frac12
        \sum_u P_U(u)\sum_{b,v}P(b,v\mid u)
        \log\frac{P(b,v\mid u)}
                  {P(b\mid u)P(v\mid u)}} \notag\\
        &=\sqrt{\frac12\,\E_U\left[
            \KL\bigl(P_{B,V\mid U}\,\|\,P_{B\mid U}\otimes P_{V\mid U}\bigr)
        \right]} \notag\\
        &=\sqrt{\frac12 I(B;V\mid U)}.
        \label{eq:risk_information_final_step}
    \end{align}
    
    Combining \eqref{eq:risk_lipschitz_step} and~\eqref{eq:risk_information_final_step},
    we obtain the result.
\end{proof}

We will also use the chain rule for mutual information. Given a sequence of random variables $A_0,\ldots,A_k$, we define $A_0^j = (A_0,\ldots,A_j)$ for $0 \leq j \leq k$, with $A_0^{-1}$ denoting the ``empty'' random variable.

\begin{lemma}\label{lem:chain_rule_information}
    Let $A_0,\ldots,A_k,Y$ be finite-valued random variables. Then
    \begin{align*}
        \sum_{j=0}^k I(A_j;Y\mid A_0^{j-1})=I(A_0^k;Y)\leq H(Y).
    \end{align*}
\end{lemma}
\begin{proof}
    The equality is a well-known property~\cite{cover1999elements}. The inequality follows from $I(A_0^k;Y)=H(Y)-H(Y\mid A_0^k)\leq H(Y)$.
\end{proof}

Finally, the next lemma connects the empirical quantities from the prediction problem with the
function $\Risk$.

\begin{lemma}\label{lem:empirical_risk_identities}
    Let $x\in\bits^n$, let $T$ be uniform on $\{1,\ldots,n\}$, and define
    $X_j=x_{T+j}$ using the cyclic convention. Then, for every $j\geq0$,
    \begin{align*}
        \pi^{\markovStrategyName}_j(x)=\Risk(X_j\mid X_0^{j-1}).
    \end{align*}
\end{lemma}

\begin{proof}
    For $w\in\bits^j$ and $b\in\bits$, let
    \begin{align*}
        N_x(wb)&=\left|\{1\leq t\leq n:x_t^{t+j-1}=w,\ x_{t+j}=b\}\right|,\\
        N_x(w)&=N_x(w0)+N_x(w1).
    \end{align*}
    We have
    \begin{equation*}
        \Prob\{X_j=b\mid X_0^{j-1}=w\}=\frac{N_x(wb)}{N_x(w)}
    \end{equation*}
    whenever $N_x(w)>0$. Therefore Lemma~\ref{lem:bayes_rule} gives
    \begin{align*}
        \Risk(X_j\mid X_0^{j-1})
        &=\sum_{w\in\bits^j}\Prob\{X_0^{j-1}=w\}
          \min_{b\in\bits}\Prob\{X_j=b\mid X_0^{j-1}=w\} \notag\\
        &=\sum_{\substack{w\in\bits^j:\ N_x(w)>0}}\frac{N_x(w)}{n}
          \min\left\{\frac{N_x(w0)}{N_x(w)},\frac{N_x(w1)}{N_x(w)}\right\} \notag\\
        &=\frac1n\sum_{w\in\bits^j}\min\{N_x(w0),N_x(w1)\}
        =\pi^{\markovStrategyName}_j(x). \qedhere
    \end{align*}
\end{proof}

\textbf{Sketch of the general argument.} With these tools in place, we can describe the general argument we will use to get all our results. For every computational model (such as probabilistic automata or finite-dimensional quantum automata) we will show that its error frequency on a sequence $x$ is related, up to a negligible correction term, to an expression of the form $\Risk(X_j \mid X_{0}^{j-1}, M)$, where $X_j$ and $X_{0}^{j-1}$ are defined as in Lemma~\ref{lem:empirical_risk_identities} and $M$ is a random variable representing the information about the past stored by the computational model (namely, its \textit{memory}). Then, using Lemmas~\ref{lem:risk_information} and~\ref{lem:empirical_risk_identities} we will argue that the difference in performance between using $M$ to make predictions and the best Markov predictor available is bounded by an expression depending on the mutual information $I(X_j; M \mid X_0^{j-1})$. After some elementary algebraic manipulations (such as Lemma~\ref{lem:chain_rule_information}) we will bound this expression by a formula depending on $H(M)$, the entropy of the memory. Finally, we will argue that for each computational model this bound converges to zero as we consider longer and longer prefixes of the sequence. A key property we need for the last step is that $M$ has constant support or support that grows sufficiently slowly (this will be the case for probabilistic automata and counter automata, respectively). Otherwise (such as in the case of stack automata), we will not be able to prove that the bound converges to zero.

\section{Probabilistic automata}\label{section:probabilistic_automata}

A \textit{probabilistic finite-state strategy} with $S \in \N$ states is a pair
$\probAutomata=(g,f)$, where
\begin{align*}
    g:\states{S}\times\bits\to\DeltaSet{\states{S}},
    \qquad
    f:\states{S}\to\DeltaSet{\bits}.
\end{align*}
We use $g(s,b)(s')$ to denote the probability of transitioning from $s$ to $s'$ after
reading $b$, and $f(s)(1)$ to denote the probability of predicting $1$ while in state $s$.
Starting from $Q_1=1$, a run on $x=x_1\cdots x_n$ is generated by sampling successive states according to
\begin{equation*}
    Q_{t+1}\mid Q_t\sim g(Q_t,x_t).
\end{equation*}
Each transition and prediction uses independent randomness, conditional on
the current state and, for the transition, the observed input. If $\widehat X_t\sim f(Q_t)$ is the randomized prediction
for $x_t$, made before reading $x_t$, the expected loss is
\begin{equation*}
    \misses_{\probAutomata}(x)
    =\frac1n\sum_{t=1}^n\Prob\{\widehat X_t\neq x_t\}
    =\Prob_{T,\Omega}\{\widehat X_T\neq x_T\},
\end{equation*}
where $T$ is uniform on $\{1,\ldots,n\}$, independently of all the automaton's
randomness, and $\Omega$ denotes the randomness in both $g$ and $f$.

Let $\allProbAutomata_S$ be the compact set of all probabilistic strategies with $S$ states.
Define
\begin{equation*}
    \pi_S^{\probFiniteStateStrategyName}(x)=\min_{\probAutomata\in\allProbAutomata_S}\misses_{\probAutomata}(x).
\end{equation*}
The minimum exists because $\allProbAutomata_S$ is compact and the loss is a continuous
function of the transition and output probabilities. For infinite sequences, set
\begin{equation}\label{eq:rho_infinite}
    \pi_S^{\probFiniteStateStrategyName}(X)=\limsup_{n\to\infty}\pi_S^{\probFiniteStateStrategyName}(X_1^n),
    \qquad
    \pi^{\probFiniteStateStrategyName}(X)=\lim_{S\to\infty}\pi_S^{\probFiniteStateStrategyName}(X).
\end{equation}
Since deterministic automata are a
special case of probabilistic automata, we have
\begin{equation}\label{eq:rho_le_pi}
    \pi_S^{\probFiniteStateStrategyName}(x)\leq \pi_S^{\finiteStateStrategyName}(x),
    \qquad
    \pi^{\probFiniteStateStrategyName}(X)\leq \pi^{\finiteStateStrategyName}(X)=\pi^{\markovStrategyName}(X).
\end{equation}
Thus the nontrivial direction is to prove that probabilistic transitions cannot reduce the
asymptotic value below $\pi^{\markovStrategyName}(X)$.

We now prove an analogue of Lemma~\ref{lem:empirical_risk_identities} for probabilistic automata. 

\begin{lemma}\label{lem:empirical_risk_probabilistic}
    Fix $n\geq1$, a sequence $x \in \{0,1\}^n$, and define $T$ and $X_j$ as in Lemma~\ref{lem:empirical_risk_identities}, with $T$ independent of the automaton's randomness. Let $(g, f)$ be a probabilistic automaton
    and $Q_t$ be the random state before reading $x_t$, with the run continued on the
    periodic extension of $x$ when $t>n$. Define
    \begin{equation*}
        r_{g,j}(x)=\Risk(X_j\mid X_0^{j-1},Q_T).
    \end{equation*}
    Then, for every integer $j\geq0$,
    \begin{equation}\label{eq:delayed_state_bound}
        r_{g,j}(x)\leq \misses_{(g,f)}(x)+\frac{j}{n}.
    \end{equation}
\end{lemma}

\begin{proof}
    Given $(Q_T,X_0^{j-1})$, one can simulate $j$ transitions starting at $Q_T$
    on the input block $X_0^{j-1}$ and predict the next bit by sampling from $f(Q_{T+j})$.
    This gives a randomized prediction rule based on
    $(Q_T,X_0^{j-1})$ whose output has the same distribution as the one produced by the automaton itself at time $T+j$. By the
    remark following Lemma~\ref{lem:bayes_rule}, the \emph{optimal} rule based on $(Q_T,X_0^{j-1})$
    performs at least as well as this randomized one. Hence
    \begin{equation*}
        r_{g,j}(x)
        \leq
        \frac1n\sum_{t=1}^n
            \Prob\left\{\widehat X_{t+j}\neq x_{t+j}\right\},
    \end{equation*}
    where $x$ is read periodically after time $n$ and the run of $g$ is continued on that
    periodic extension. The right-hand side is the loss of $(g,f)$ on the shifted
    interval $j+1,\ldots,n+j$, while the original average defining $\misses_{(g,f)}(x)$ uses the interval
    $1,\ldots,n$. These two intervals have $n-j$ common terms when $j<n$,
    so replacing the missing terms can increase the average by at most $j/n$. If $j\geq n$ the result is immediate.
\end{proof}

We now prove the probabilistic extension of Eq.~\eqref{eq:feder_finite_estimate}.

\begin{proposition}\label{prop:fixed_g_bound}
    For all integers $S,n\geq1$ and $k\geq0$, every $x\in\bits^n$, and every probabilistic automaton $(g, f)$ on $S$ states,
    \begin{equation}\label{eq:fixed_g_bound}
        \pi_k^{\markovStrategyName}(x)
        \leq
        \misses_{(g,f)}(x)+\sqrt{\frac{\log S}{2(k+1)}}+\frac{k}{2n}.
    \end{equation}
\end{proposition}

\begin{proof}
    Let $T,Q_T,X_0,\ldots,X_k$ be as in Lemma~\ref{lem:empirical_risk_probabilistic}. Since $\pi_k^{\markovStrategyName}(x)\leq\pi_j^{\markovStrategyName}(x)\text{ for }j\leq k$, we have
    \begin{align*}
        \pi_k^{\markovStrategyName}(x)-\misses_{(g,f)}(x)
        &\leq \frac1{k+1}\sum_{j=0}^k\bigl(\pi_j^{\markovStrategyName}(x)-\misses_{(g,f)}(x)\bigr).
    \end{align*}
    Applying Eq.~\eqref{eq:delayed_state_bound} to each summand gives
    \begin{align*}
        \pi_k^{\markovStrategyName}(x)-\misses_{(g,f)}(x)
        &\leq
        \frac1{k+1}\sum_{j=0}^k\bigl(\pi_j^{\markovStrategyName}(x)-r_{g,j}(x)\bigr)
        +\frac1{k+1}\sum_{j=0}^k\frac{j}{n}.
    \end{align*}
    By Lemma~\ref{lem:empirical_risk_identities} we have $\pi_j^{\markovStrategyName}(x)=\Risk(X_j\mid X_0^{j-1})$, 
    while by Lemma~\ref{lem:empirical_risk_probabilistic} we have $r_{g,j}(x)=\Risk(X_j\mid X_0^{j-1},Q_T)$. Lemma~\ref{lem:risk_information} therefore yields, for each $j$,
    \begin{equation*}
        \pi_j^{\markovStrategyName}(x)-r_{g,j}(x)
        \leq
        \sqrt{\frac12 I(X_j;Q_T\mid X_0^{j-1})}.
    \end{equation*}
    Averaging and applying Jensen's inequality gives
    \begin{align*}
        \frac1{k+1}\sum_{j=0}^k\bigl(\pi_j^{\markovStrategyName}(x)-r_{g,j}(x)\bigr)
        &\leq
        \frac1{k+1}\sum_{j=0}^k
        \sqrt{\frac12 I(X_j;Q_T\mid X_0^{j-1})} \notag\\
        &\leq
        \sqrt{\frac{1}{2(k+1)}
        \sum_{j=0}^k I(X_j;Q_T\mid X_0^{j-1})}. 
    \end{align*}
    Now Lemma~\ref{lem:chain_rule_information}, applied to
    $A_j=X_j$, gives
    \begin{align*}
        \sum_{j=0}^k I(X_j;Q_T\mid X_0^{j-1})
        &=I(X_0^k;Q_T) \leq H(Q_T).
    \end{align*}
    Finally, $Q_T$ takes at most $S$ values, so $H(Q_T)\leq\log S$. Putting everything together, we obtain
    \begin{align*}
        \pi_k^{\markovStrategyName}(x)-\misses_{(g,f)}(x)
        &\leq
        \sqrt{\frac{\log S}{2(k+1)}}
        +\frac1{k+1}\sum_{j=0}^k\frac{j}{n}\\ 
        &\leq\sqrt{\frac{\log S}{2(k+1)}}
        +\frac{k}{2n}. \qedhere{}
    \end{align*}
\end{proof}

As an immediate corollary, we can relate $\pi_k^{\markovStrategyName}$ and $\pi_S^{\probFiniteStateStrategyName}$ for every finite sequence.

\begin{corollary}\label{coro:feder_extension}
    For all integers $S,n\geq1$ and $k\geq0$, and every $x\in\bits^n$,
    \begin{equation*}
        \pi_k^{\markovStrategyName}(x)
        \leq
        \pi_S^{\probFiniteStateStrategyName}(x)+\sqrt{\frac{\log S}{2(k+1)}}+\frac{k}{2n}.
    \end{equation*}
\end{corollary}

\begin{proof}
    Proposition~\ref{prop:fixed_g_bound} holds for every probabilistic automaton $(g,f)$ with $S$ states, and so the result is obtained by minimizing over $\allProbAutomata_S$.
\end{proof}

Finally, we take limits in the appropriate order.

\begin{theorem}\label{thm:rho_equals_mu}
    For every $X\in\bits^\omega$,
    \begin{equation*}
        \pi^{\probFiniteStateStrategyName}(X)=\pi^{\markovStrategyName}(X).
    \end{equation*}
\end{theorem}

\begin{proof}
    The inequality $\pi^{\probFiniteStateStrategyName}(X)\leq\pi^{\markovStrategyName}(X)$ follows from Eq.~\eqref{eq:rho_le_pi}. For the converse, apply Corollary~\ref{coro:feder_extension} to $x=X_1^n$ and take $\limsup_{n\to\infty}$ with
    $S$ and $k$ fixed. The last term vanishes, and we get
    \begin{equation*}
        \pi_k^{\markovStrategyName}(X)\leq\pi_S^{\probFiniteStateStrategyName}(X)+\sqrt{\frac{\log S}{2(k+1)}}.
    \end{equation*}
    Letting $k\to\infty$ gives $\pi^{\markovStrategyName}(X)\leq\pi_S^{\probFiniteStateStrategyName}(X)$ for every fixed $S$, and then taking
    $S\to\infty$ yields $\pi^{\markovStrategyName}(X)\leq\pi^{\probFiniteStateStrategyName}(X)$.
\end{proof}

Thus, we have proven that probabilistic automata are no better than Markov predictors at predicting sequences. Moreover, note that the bound in Proposition~\ref{prop:fixed_g_bound} can be used to decide which is the window size necessary for the best Markov predictor to properly approximate a given probabilistic automaton. We remark that the fact that randomness in automata does not improve the predictability of a sequence (when compared, for instance, with deterministic automata) was previously observed in the gambling formalism~\cite{bienvenu2026characterizing,bienvenu2025agafonov,lechine2024agafonov}.

The proofs for the other computational models will repeat the structure of the proof of Proposition~\ref{prop:fixed_g_bound}. Thus, in many cases we will skip some elementary algebraic computations and simply refer to the equations given in this section.

\paragraph{Alternative definition.} There is another possible definition for $\pi^{\probFiniteStateStrategyName}$. Note that the prefixwise value in
\eqref{eq:rho_infinite} can use a different probabilistic automaton for each prefix. Thus, a more ``operational'' definition fixes the automaton first, as
\begin{equation*}
    \overline\pi_S^{\probFiniteStateStrategyName}(X)
    =\inf_{\probAutomata\in\allProbAutomata_S}
        \limsup_{n\to\infty}\misses_{\probAutomata}(X_1^n),
    \qquad
    \overline\pi^{\probFiniteStateStrategyName}(X)=\lim_{S\to\infty}\overline\pi_S^{\probFiniteStateStrategyName}(X).
\end{equation*}
For every $S$ we have
\begin{equation*}
    \pi_S^{\probFiniteStateStrategyName}(X)\leq \overline\pi_S^{\probFiniteStateStrategyName}(X),
\end{equation*}
because $\pi_S^{\probFiniteStateStrategyName}(x)\leq
\misses_{\probAutomata}(x)$ for every fixed $\probAutomata$ with $S$ states and every finite sequence $x$.

In the same way we can define analogous notions $\overline\pi^{\markovStrategyName}$
and $\overline\pi^{\finiteStateStrategyName}$ that fix the Markov or automaton
predictor before taking the limit, respectively:
\begin{align*}
    \overline\pi^{\markovStrategyName}(X)
    &=\lim_{k\to\infty}\min_{\markovStrategy\in\allMarkovStrategies_k}
      \limsup_{n\to\infty}\misses_{\markovStrategy}(X_1^n),\\
    \overline\pi^{\finiteStateStrategyName}(X)
    &=\lim_{S\to\infty}\min_{\automata\in\allAutomata_S}
      \limsup_{n\to\infty}\misses_{\automata}(X_1^n).
\end{align*}
A simple diagonalization argument shows
that fixing a deterministic predictor before taking the limsup can change the
asymptotic value.

\begin{proposition}\label{prop:overline_version_is_different}
    There exists a sequence $X \in \{0,1\}^\omega$ such that $\overline\pi^{\finiteStateStrategyName}(X) = \overline\pi^{\markovStrategyName}(X) = 1$ and $\pi^{\finiteStateStrategyName}(X)= \pi^{\markovStrategyName}(X) \leq \frac{1}{2}$.
\end{proposition}

\begin{proof}[Sketch of the proof]
    We construct a sequence $X \in \{0,1\}^\omega$ by diagonalizing against every
    deterministic finite-state automaton. More precisely, we enumerate all such
    automata with repetitions as $\mathcal{A}_1,\mathcal{A}_2,\ldots$, with each
    one appearing infinitely often, and pick a sequence $\{n_i\}_{i\geq1}$
    with $n_i/n_{i+1}\to0$. Then, the block $X_{n_i+1}^{n_{i+1}}$ is chosen
    by taking the opposite of each prediction made by $\mathcal{A}_i$ after
    processing the bits already constructed. Every fixed strategy then has
    prefixes on which its error approaches
    $1$. Meanwhile, $\pi^{\finiteStateStrategyName}(X)= \pi^{\markovStrategyName}(X) \leq 1/2$ because these values are bounded by $1/2$ by definition (for each prefix, one of the constant predictors must attain an error at most $1/2$). The complete construction
    can be found in the Appendix.
\end{proof}

Interestingly, we have the opposite result for probabilistic finite-state
prediction strategies: the two asymptotic definitions agree.

\begin{proposition}\label{prop:overline_rho_and_rho}
    For every $X \in \{0,1\}^\omega$, we have
    $\pi^{\probFiniteStateStrategyName}(X) = \overline\pi^{\probFiniteStateStrategyName}(X)$.
\end{proposition}

\begin{proof}[Sketch of the proof]
    To obtain the result, we show that, for every integer $k\geq0$, there exists
    a fixed probabilistic automaton $\mathcal{P}_k$ such that, for every $n\geq1$ and
    $x\in\bits^n$,
    \begin{equation}\label{eq:finite_state_learning_bound}
        \misses_{\mathcal{P}_k}(x)
        \leq \pi_k^{\markovStrategyName}(x)
        +\frac{k}{2n}+\frac{2^k(k+1)}{4n}+\frac{1}{4(k+1)}.
    \end{equation}
    The probabilistic automaton $\mathcal{P}_k$ stores, for each $w\in\{0,1\}^k$,
    a prediction probability and updates it toward the
    observed bit. Its state transitions are deterministic, and its predictions
    are randomized. See the Appendix for the details.
    Taking $x = X_1^n$ and $\limsup_{n\to\infty}$ for this fixed strategy, and then $k\to\infty$,
    gives $\overline\pi^{\probFiniteStateStrategyName}(X)
    \leq\pi^{\markovStrategyName}(X)=\pi^{\probFiniteStateStrategyName}(X)$.
\end{proof}

\section{Automata with counters}\label{section:counter_automata}

We next consider deterministic finite automata equipped with counters taking values in $\N$. Fix integers $d,S\geq1$, and for $c=(c_1,\ldots,c_d)\in\N^d$, let $z(c)\in\{0,1\}^d$ be its zero test, defined by
\begin{equation*}
    z(c)_r=1 \quad\Longleftrightarrow\quad c_r=0.
\end{equation*}
An \textit{$S$-state deterministic $d$-counter strategy} is a pair $\mathcal{C}=(g,f)$, where
\begin{align*}
    g &: \states{S}\times\{0,1\}^d\times\bits
        \longrightarrow \states{S}\times\{-1,0,1\}^d,\\
    f &: \states{S}\times\{0,1\}^d\longrightarrow\bits.
\end{align*}
The configurations of $\mathcal{C}$ are the elements of $\states{S}\times\N^d$. If the current configuration is $(s,c)$, the next input bit is $b$, and $g(s,z(c),b)=(s',u)$, then the new configuration is $(s',c+u)$. We require $u_r\neq -1$ whenever $c_r=0$ so the counters never become negative. The initial configuration is $(1,0^d)$, and the prediction made in configuration $(s,c)$ is $f(s,z(c))$. Thus, the automaton may test whether each counter is zero, but it cannot otherwise inspect its value.

Fix $x\in\bits^n$, with $n\geq1$, and let $(s_t,c_t)$ be the configuration
\emph{before} reading $x_t$. Thus $(s_1,c_1)=(1,0^d)$ and
$(s_{t+1},c_{t+1})$ is obtained by applying the transition on $x_t$.
We define
\begin{equation*}
    \misses_{\mathcal{C}}(x)
    =\frac1n\sum_{t=1}^n
      \1\!\left\{f(s_t,z(c_t))\neq x_t\right\}.
\end{equation*}
Let $\mathbb{C}_{S,d}$ denote the set of all such strategies, and define
\begin{align*}
    \pi_{S,d}^{\counterFiniteStateStrategyName}(x)
        &=\min_{\mathcal{C}\in\mathbb{C}_{S,d}}
          \misses_{\mathcal{C}}(x),\\
    \pi_{S,d}^{\counterFiniteStateStrategyName}(X)
        &=\limsup_{n\to\infty}\pi_{S,d}^{\counterFiniteStateStrategyName}(X_1^n),\\
    \pi_{d}^{\counterFiniteStateStrategyName}(X)
        &=\lim_{S\to\infty}\pi_{S,d}^{\counterFiniteStateStrategyName}(X).
\end{align*}

Note that, if the current configuration of the automaton is $(s,c_1,\ldots,c_d)$
with $c_i>k$, then for predictions at future times $0,\ldots,k$ we can be sure
that the $i$-th counter is nonzero, and thus its precise value is irrelevant. This implies that, if we are only interested in the
predictions of the automaton in a finite window, only finitely many
configurations can be distinguished. The following lemma makes this intuition precise.

\begin{lemma}\label{lem:counter_window_risk}
    Let $\mathcal{C}$ be an $S$-state deterministic $d$-counter strategy,
    $k\geq0$, $n\geq1$, and $x\in\bits^n$. Define $T$ and $X_j$ in the same way as in
    Lemma~\ref{lem:empirical_risk_identities}, and continue the run on the periodic
    extension of $x$ after time $n$. Let the truncation map be
    \begin{equation*}
        \tau_k(r)=
        \begin{cases}
            r, & 0\leq r\leq k,\\
            \star, & r>k,
        \end{cases}
    \end{equation*}
    and take $Z_k=\bigl(s_T,\tau_k(c_{T,1}),\ldots,
        \tau_k(c_{T,d})\bigr)$.
        
    For every $0\leq j\leq k$, define the error of the optimal finite-window predictor using a window of length $j$ by
    \begin{equation}\label{eq:counter_delayed_risk_def_labeled}
        r_{\mathcal{C},k,j}(x)
        =\Risk(X_j\mid X_0^{j-1},Z_k).
    \end{equation}
    Then, $Z_k$ takes at most $S(k+2)^d$ different values, and
    \begin{equation*}
        r_{\mathcal{C},k,j}(x)
        \leq
        \misses_{\mathcal{C}}(x)+\frac{j}{n}.
    \end{equation*}
\end{lemma}

\begin{proof}
    The random variable $Z_k$ takes at most $S(k+2)^d$ different values because
    each truncated counter takes one of the $k+2$ values $0,1,\ldots,k,\star$.
    To simulate the next $j\leq k$ transitions, replace every $\star$ in $Z_k$
    by $k+1$ and run $\mathcal{C}$ on $X_0^{j-1}$. This
    simulation gives exactly the same prediction that the automaton makes at time $T+j$.
    It follows that, for every $0\leq j\leq k$, there is a deterministic
    predictor function $h_{\mathcal{C},k,j}$ such that
    \begin{equation*}
        h_{\mathcal{C},k,j}(X_0^{j-1},Z_k)
        =f(s_{T+j},z(c_{T+j})).
    \end{equation*}
    Since $h_{\mathcal{C},k,j}$ is one of the predictors considered in
    Eq.~\eqref{eq:counter_delayed_risk_def_labeled},
    \begin{equation*}
        r_{\mathcal{C},k,j}(x)
        \leq
        \frac{1}{n} \sum_{t=1}^n\1\!\left\{f(s_{t+j},z(c_{t+j}))\neq x_{t+j}\right\}.
    \end{equation*}
    The right-hand side is the error of $\mathcal{C}$ on the shifted interval
    $j+1,\ldots,n+j$, while the original average defining $\misses_{\mathcal{C}}(x)$
    uses the interval $1,\ldots,n$. We can shift this as we did
    in Lemma~\ref{lem:empirical_risk_probabilistic}, and this introduces
    the correction term $j/n$.
\end{proof}

Using this lemma, we obtain the following bound, which resembles the one given in Proposition~\ref{prop:fixed_g_bound}.

\begin{proposition}\label{prop:counter_window_labeled}
    Let $\mathcal{C}$ be an $S$-state deterministic $d$-counter strategy. For all
    integers $k\geq0$ and $n\geq1$, and every $x\in\bits^n$,
    \begin{equation*}
        \pi_k^{\markovStrategyName}(x)
        \leq
        \misses_{\mathcal{C}}(x)
        +\sqrt{\frac{\log\bigl(S(k+2)^d\bigr)}{2(k+1)}}
        +\frac{k}{2n}.
    \end{equation*}
\end{proposition}

\begin{proof}
     We apply the same argument as in Proposition~\ref{prop:fixed_g_bound}, using Lemma~\ref{lem:counter_window_risk} in place of Lemma~\ref{lem:empirical_risk_probabilistic} to compare $r_{\mathcal{C},k,j}(x)$ with $\misses_{\mathcal{C}}(x)$. Namely, we obtain
    \begin{equation*}
        \pi_k^{\markovStrategyName}(x)-\misses_{\mathcal{C}}(x)
        \leq
        \frac1{k+1}\sum_{j=0}^k
        \bigl(\pi_j^{\markovStrategyName}(x)-r_{\mathcal{C},k,j}(x)\bigr)
        +\frac1{k+1}\sum_{j=0}^k\frac{j}{n}.
    \end{equation*}
    Rewriting $\pi_j^{\markovStrategyName}(x)$ and $r_{\mathcal{C}, k, j}(x)$ in terms of $\Risk$ and using Lemma~\ref{lem:risk_information} we get
    \begin{equation*}
        \pi_j^{\markovStrategyName}(x)-r_{\mathcal{C},k,j}(x)
        \leq
        \sqrt{\frac12 I(X_j;Z_k\mid X_0^{j-1})}.
    \end{equation*}
    Averaging, applying Jensen's inequality and Lemma~\ref{lem:chain_rule_information}, we conclude
    \begin{equation*}
        \pi_k^{\markovStrategyName}(x)-\misses_{\mathcal{C}}(x)
        \leq
        \sqrt{\frac{H(Z_k)}{2(k+1)}}+\frac{k}{2n}.
    \end{equation*}
    Finally, using that $H(Z_k) \leq \log(S(k+2)^d)$ we obtain the result.
\end{proof}

As an immediate consequence, we obtain

\begin{theorem}\label{thm:counter_markov}
    For every fixed number of counters $d\geq1$ and every $X\in\bits^\omega$,
    \begin{equation*}
        \pi_{d}^{\counterFiniteStateStrategyName}(X)=\pi^{\markovStrategyName}(X).
    \end{equation*}
\end{theorem}

\begin{proof}
    A finite-state strategy can ignore the counters, so
    $\pi_{d}^{\counterFiniteStateStrategyName}(X)
    \leq\pi^{\finiteStateStrategyName}(X)=\pi^{\markovStrategyName}(X)$.
    For the other direction, minimizing Proposition~\ref{prop:counter_window_labeled}
    over $\mathcal{C}\in\mathbb{C}_{S,d}$ and then taking the limsup as $n \to \infty$
    gives, for every fixed $S,d,$ and $k$,
    \begin{equation*}
        \pi_k^{\markovStrategyName}(X)
        \leq
        \pi_{S,d}^{\counterFiniteStateStrategyName}(X)
        +\sqrt{\frac{\log\bigl(S(k+2)^d\bigr)}{2(k+1)}}.
    \end{equation*}
    Taking $k \to \infty$ and then $S\to \infty$ gives the result.
\end{proof}

Thus, we have proven that a fixed number of counters does not improve the predictability of a sequence. A similar result was already proven in the gambling context by Becher et al.~\cite{becher2015normality}. However, note how the proof derived here is somewhat ``simpler'' and is obtained directly by generalizing an argument that works for deterministic and probabilistic automata. In particular, the key point to consider when deciding whether the general technique would work is to bound the amount of information that the computational model can carry after reading a window of size $k$: if the entropy of this variable grows sublinearly with $k$, then the correction term converges to zero. In the case of a counter automaton with $S$ states and $d$ counters, this entropy was bounded by $\log\bigl(S(k+2)^d\bigr)$, which is $o(k)$.

\section{Finite-dimensional quantum predictors}\label{section:quantum_predictors}

We now extend the argument for probabilistic predictors to predictors with a finite-dimensional quantum
memory. We introduce the required quantum formalism explicitly, so that the section can be read without
extensive prior knowledge of quantum computing.
For the definitions and basic properties used below, including density matrices, quantum operations,
measurements, partial traces, and quantum entropy and information, see~\cite{nielsen2010quantum,watrous2018theory}.

\paragraph{Quantum states, operations, and measurements.}
A finite-dimensional Hilbert space $\hilbert$ is a finite-dimensional complex vector space equipped
with an inner product. Let $\mathcal L(\hilbert)$ denote the vector space of linear operators on
$\hilbert$ (which, after choosing a basis, can be thought of as a set of matrices). The trace $\Tr$ of an operator is the
sum of its diagonal entries when given as a matrix. A \emph{density matrix} on
$\hilbert$ is a positive semidefinite operator of trace one, and we write
\begin{equation*}
    \Dens(\hilbert)
    =\{\rho\in\mathcal L(\hilbert):\rho\succeq0,\ \Tr(\rho)=1\}
\end{equation*}
for the set of all \textit{density matrices}. In our quantum automata model, the internal state of the quantum memory will be represented using density matrices, since this is the standard approach to representing mixed states in quantum physics~\cite{nielsen2010quantum}. Mixed states describe situations where the randomness has two origins: the intrinsic randomness of quantum mechanics, plus classical uncertainty about which quantum state the system is in.

A \emph{quantum operation} is a completely positive, trace-nonincreasing linear map
$\mathcal N:\mathcal L(\hilbert)\longrightarrow\mathcal L(\hilbert)$\footnote{Complete positivity means that $\mathcal N\otimes\operatorname{id}$ preserves positive
semidefinite operators for every identity map $\operatorname{id}$ on a finite-dimensional ancillary subsystem.}.
A \emph{quantum channel} is a quantum operation that is trace preserving. Thus, a channel maps every
density matrix to another density matrix and describes the evolution of a state. A finite family of quantum operations
$(\mathcal M_a)_{a\in A}$ over a set $A$ is a \emph{quantum instrument} if $\sum_{a\in A}\mathcal M_a$ is trace preserving.

We will use quantum channels to model the update of the quantum memory after reading a bit from the input string. For quantum instruments, each map $\mathcal M_a$ represents a possible branch of the state evolution in which the instrument reports outcome $a$ after measuring the quantum memory.
If the memory is in state $\rho$, the probability of outcome $a$ is
\begin{equation*}
    \Pr\{a\mid\rho\}=\Tr\bigl(\mathcal M_a(\rho)\bigr).
\end{equation*}
Note that by the defining property of the family $(\mathcal{M}_a)_{a\in A}$ these numbers are non-negative and sum up to one. Whenever $\Pr\{a\mid\rho\}>0$, the normalized state after observing $a$ is
\begin{equation*}
    \rho^{(a)}
    =\frac{\mathcal M_a(\rho)}{\Tr\bigl(\mathcal M_a(\rho)\bigr)}.
\end{equation*}

We now introduce our model of finite-dimensional quantum automata.

\begin{definition}\label{def:quantum_predictor}
    A $D$-dimensional \emph{quantum predictor} $\quantumAutomata$ over a Hilbert space $\hilbert_D$ of
    dimension $D\geq1$ is given by:
    \begin{itemize}
        \item an initial state $\rho_1\in\Dens(\hilbert_D)$,
        \item a finite outcome set $A$, a quantum instrument
        $(\mathcal M_a)_{a\in A}$ on $\hilbert_D$, and a prediction map
        $f:A\to\bits$,
        \item for each $a\in A$ and $b\in\bits$, a quantum channel
        $\Phi_{a,b}$ on $\hilbert_D$.
    \end{itemize}
\end{definition}

Let $\rho$ be the state of the predictor immediately before observing a bit $b$. The predictor applies
its instrument, obtains an outcome $a$, and predicts $f(a)$. After the true bit $b$ is revealed, it
applies $\Phi_{a,b}$ to the corresponding measurement branch. Thus, the next state is
\begin{equation*}
    \rho' = \frac{\Phi_{a,b}\bigl(\mathcal M_a(\rho)\bigr)}
                     {\Tr\bigl(\mathcal M_a(\rho)\bigr)}.
\end{equation*}

This model extends probabilistic automata as a quantum instrument measuring in the basis that diagonalizes the state $\rho$ is just a classical probability. Moreover, this also allows us to represent a ``classical-quantum'' predictor with $S$ classical states and a $d$-dimensional quantum register by embedding it in $\mathbb C^S\otimes\mathbb C^d$.

\paragraph{Conditional and average memory states.}
Fix an input word $x=x_1\cdots x_n$. For an outcome history $h=a_1\cdots a_{t-1}$, define the
unnormalized states
\begin{equation*}
    \sigma_1^{\lambda}=\rho_1,
    \qquad
    \sigma_{t+1}^{ha}
    =\Phi_{a,x_t}\bigl(\mathcal M_a(\sigma_t^h)\bigr),
\end{equation*}
where $\lambda$ is the empty word. Then, $\Tr(\sigma_t^h)$ is the probability of history $h$ on
this input, and the \textit{conditional} memory state is
$\rho_t^h=\sigma_t^h/\Tr(\sigma_t^h)$ (when considering histories of positive probability).

We denote by $\rho_t$ the \textit{average} memory state after reading the first $t-1$ bits of $x_1\ldots x_n$. If we unify the measurement and evolution operators as $\Psi_b=\sum_{a\in A}\Phi_{a,b}\circ\mathcal M_a$, then averaging over histories gives
\begin{equation}\label{eq:quantum_average_recursion}
    \rho_t=\sum_{h\in A^{t-1}}\sigma_t^h,
    \qquad
    \rho_{t+1}=\Psi_{x_t}(\rho_t).
\end{equation}

We also introduce the following notation. For $c\in\bits$, define
\begin{equation}\label{eq:effective_prediction_povm}
    F_c
    :=\sum_{\substack{a\in A:\,f(a)=c}}\mathcal M_a^*(I),
\end{equation}
where $\mathcal M_a^*$ is the adjoint map, characterized by
\begin{equation*}
    \Tr\bigl(Y\mathcal M_a(X)\bigr)
    =\Tr\bigl(\mathcal M_a^*(Y)X\bigr)
\end{equation*}
for all operators $X,Y$, where $I$ is the identity operator. The two operators $F_0,F_1$ are positive semidefinite and satisfy
\begin{equation*}
    F_0+F_1=\sum_{a\in A}\mathcal M_a^*(I)=I.
\end{equation*}
Thus $(F_0,F_1)$ is a two-outcome positive operator-valued measure (POVM), which is the quantum
analogue of a randomized test~\cite{nielsen2010quantum}. Intuitively, $\Tr(F_c\rho)$ is the probability of predicting $c$ when the memory is in state $\rho$. Indeed,
\begin{align*}
    \Tr(F_c\rho)
    &=\sum_{\substack{a\in A:\,f(a)=c}}
      \Tr\bigl(\mathcal M_a^*(I)\rho\bigr)=\sum_{\substack{a\in A:\,f(a)=c}}
      \Tr\bigl(\mathcal M_a(\rho)\bigr).
\end{align*}

For a word $x\in\bits^n$, the probability of an error at step $t$ is given by
\begin{align*}
    \ell_t(\quantumAutomata,x)
    &=\Pr\{\widehat X_t\neq x_t\}\\
    &=\sum_{h\in A^{t-1}}\sum_{\substack{a\in A:\ f(a)=1-x_t}}
      \Tr\bigl(\mathcal M_a^*(I)\sigma_t^h\bigr)\\
    &=\sum_{h\in A^{t-1}}
      \Tr\left(
          \left(\sum_{\substack{a\in A:\ f(a)=1-x_t}}
          \mathcal M_a^*(I)\right)\sigma_t^h
      \right)\\
    &=\sum_{h\in A^{t-1}}
      \Tr\bigl(F_{1-x_t}\sigma_t^h\bigr)\\
    &=\Tr\left(
          F_{1-x_t}\sum_{h\in A^{t-1}}\sigma_t^h
      \right)\\
    &=\Tr\bigl(F_{1-x_t}\rho_t\bigr).
\end{align*}
Namely, for each history $h$ of length $t-1$ we consider the probability of incorrectly predicting the next bit $x_t$, weighted by the probability of that history. Then, the overall loss of $\quantumAutomata$ on the sequence is the expected fraction of errors:
\begin{equation*}
    \misses_{\quantumAutomata}(x)
    =\frac1n\sum_{t=1}^n\ell_t(\quantumAutomata,x).
\end{equation*}

Let $\mathbb Q_D$ denote the set of all $D$-dimensional quantum predictors and define
\begin{equation*}
    \pi^{\quantumStrategyName}_D(x)
    =\inf_{\quantumAutomata\in\mathbb Q_D}
      \misses_{\quantumAutomata}(x).
\end{equation*}
For an infinite sequence $X\in\bits^\omega$, put
\begin{equation*}
    \pi^{\quantumStrategyName}_D(X)
      =\limsup_{n\to\infty}\pi^{\quantumStrategyName}_D(X_1^n),
    \qquad
    \pi^{\quantumStrategyName}(X)
      =\inf_{D\geq1}\pi^{\quantumStrategyName}_D(X).
\end{equation*}
These definitions are analogous to those in the previous sections.

\paragraph{Quantum entropy and information.} To apply the same arguments as in Proposition~\ref{prop:fixed_g_bound} we need to adapt all the relevant information-theoretic tools to the quantum context. Thus, we now recall some notions of quantum information theory that extend the classical definitions.

For a density matrix $\rho$, its von Neumann entropy is
\begin{equation*}
    S(\rho)=-\Tr(\rho\log\rho),
\end{equation*}
with the convention $0\log0=0$\footnote{In this equation, $\log \rho$ is obtained by diagonalizing $\rho$ and applying the $\log$ function to its eigenvalues. If one of them is $0$, we may ignore this fact by observing that when computing $\Tr(\rho \log \rho)$ we take the convention $0 \log 0 = 0$.}. To introduce the notion of quantum mutual information, we first recall the notions of \textit{bipartite states} and \textit{partial trace}. A bipartite state $\omega_{AQ}$ is a density matrix on a product space
$\hilbert_A\otimes\hilbert_Q$.
Its marginal on $A$ is obtained by the partial trace
\begin{equation*}
    \omega_A=\Tr_Q(\omega_{AQ})
    =\sum_i(I_A\otimes\langle e_i|)\omega_{AQ}(I_A\otimes|e_i\rangle),
\end{equation*}
where $(|e_i\rangle)_i$ is any orthonormal basis of $\hilbert_Q$ (the choice is irrelevant).
Meanwhile, the other marginal is written as $\omega_Q=\Tr_A(\omega_{AQ})$.

We define the quantum mutual information by
\begin{equation*}
    I(A;Q)_\omega
    =S(\omega_A)+S(\omega_Q)-S(\omega_{AQ}).
\end{equation*}
The subscript identifies the joint state in which the mutual information is evaluated, while the arguments inside the parentheses name the two subsystems involved. We use the same notation when these two subsystems
form only part of a larger system. More precisely, for a state
$\omega=\omega_{AQR}$, where $R$ denotes another subsystem, we consider $\omega_{AQ}=\Tr_R(\omega)$ and define
\begin{equation*}
    I(A;Q)_\omega
    :=I(A;Q)_{\omega_{AQ}}
    =S(\omega_A)+S(\omega_Q)-S(\omega_{AQ}).
\end{equation*}

A quantum state is called classical if it is diagonal in some product basis $\{|a\rangle\otimes|b\rangle\}$ of local orthonormal bases for its registers. For example, a classical state on registers
$A,B$ has the form
\begin{equation*}
    \omega_{AB}
    =\sum_{a,b}p(a,b)|a,b\rangle\!\langle a,b|,
\end{equation*}
where $p(a,b)$ is a probability distribution. We can identify this state
with classical random variables $A,B$ having joint distribution
$\Pr\{A=a,B=b\}=p(a,b)$.
Its von Neumann entropy and those of its marginals coincide with
the corresponding Shannon entropies, so $I(A;B)_\omega =I(A;B)$.

Let $U$ be a finite-valued classical register, and consider the classical-quantum state
\begin{equation*}
    \omega_{UAQ}
    =\sum_u p_u|u\rangle\!\langle u|\otimes\omega^u_{AQ}
\end{equation*}
with $p_u=\Pr\{U=u\}$, where $\omega^u_{AQ}$ is the normalized conditional state given $U=u$. The \textit{conditional} quantum mutual information is
\begin{equation*}
    I(A;Q\mid U)_\omega
    =\sum_{u}p_u\,I(A;Q)_{\omega^u}.
\end{equation*}

We now introduce the quantum analogue of the function $\Risk$. Consider a classical quantum state
\begin{equation*}
    \omega_{BUQ}
    =\sum_{b,u}|b,u\rangle\!\langle b,u|\otimes\tau_Q^{b,u},
\end{equation*}
where $B\in\bits$, $U$ is finite-valued, and the quantum states satisfy
\begin{equation*}
    \tau_Q^{b,u}\succeq0,
    \qquad
    \Tr(\tau_Q^{b,u})=\Pr\{B=b,U=u\}.
\end{equation*}
Intuitively, the orthogonal vectors $|b,u\rangle$ store the classical labels $b$ and $u$, and $\tau_Q^{b,u}$ is the quantum state associated with that event (multiplied by the probability of the
event).
For each value $u$, let $(M_{u,0},M_{u,1})$ be a binary POVM on $Q$, and define
\begin{equation}\label{eq:qbayes_def}
    \qRisk(B\mid U,Q)_\omega
    =\sum_u \inf_{\{M_{u,0},M_{u,1}\}}\left(
          \Tr(M_{u,1}\tau_Q^{0,u})
          +\Tr(M_{u,0}\tau_Q^{1,u})
      \right).
\end{equation}
This expression measures the performance of the best POVM that attempts to estimate $B$ based on $U$ and the states $\tau_Q^{b,u}$. Note, for example, that if the true bit is 1, an error occurs when the measurement outputs 0, which corresponds to the second term inside the summation.
Since $U$ is finite-valued and $Q$ is finite-dimensional, the feasible family of POVMs is compact, and since the objective is continuous, the infimum is attained.

We now adapt Lemma~\ref{lem:risk_information} to this context.

\begin{lemma}\label{lem:quantum_risk_information}
    Let $B\in\bits$, let $U$ be finite-valued and classical, and let $Q$ be a
    finite-dimensional quantum register in a classical-quantum state $\omega = \omega_{BUQ}$. Then
    \begin{equation*}
        0\leq
        \Risk(B\mid U)-\qRisk(B\mid U,Q)_\omega
        \leq
        \sqrt{\frac12 I(B;Q\mid U)_\omega}.
    \end{equation*}
\end{lemma}

\begin{proof}
    The left inequality follows by ignoring the quantum register. More formally, let $d(u)$ be an optimal ``classical'' prediction based on $U=u$. Taking
    $M_{u,d(u)}=I_Q$ and $M_{u,1-d(u)}=0$ gives error $\Risk(B\mid U)$, proving the left inequality.
    For the other direction, fix an optimal family of measurements in
    Eq.~\eqref{eq:qbayes_def} (which exists because of compactness), and let $\widehat B$ be its classical output.
    Denote the resulting classical state by
    \begin{equation*}
        \nu_{BU\widehat B}
        =\sum_{b,u,\widehat{b}}\Tr\bigl(M_{u,\widehat{b}}\tau_Q^{b,u}\bigr)
          |b,u,\widehat{b}\rangle\!\langle b,u,\widehat{b}|.
    \end{equation*}
    The prediction rule based on the classical pair
    $(U,\widehat B)$ is no worse than the particular rule that simply outputs $\widehat B$. Hence
    \begin{equation}\label{eq:bayes_rule_after_measurement}
        \Risk(B\mid U,\widehat B)_\nu
        \leq\Pr_\nu\{\widehat B\neq B\}
        =\qRisk(B\mid U,Q)_\omega.
    \end{equation}
    Lemma~\ref{lem:risk_information}, applied to the classical variables $(B,U,\widehat B)$, yields
    \begin{equation*}
        \Risk(B\mid U)-\qRisk(B\mid U,Q)_\omega
        \leq\Risk(B\mid U)-\Risk(B\mid U,\widehat B)_\nu
        \leq\sqrt{\frac12 I(B;\widehat B\mid U)_{\nu}}.
    \end{equation*}
    Conditional on each value $U=u$, measuring $Q$ cannot increase its mutual information
    with the classical bit $B$.
    This is captured by the quantum data-processing inequality\footnote{For any bipartite state $\eta_{RQ}$ and quantum channel $\mathcal E$ from $Q$ to $Q'$, the quantum data processing inequality asserts that $I(R;Q')_{(\operatorname{id}_R\otimes\mathcal E)(\eta)}\leq I(R;Q)_\eta$~\cite{watrous2018theory}.
    Here, for each fixed $u$, the channel is simply the corresponding measurement, and in this case the inequality is also known as the Holevo bound~\cite{holevo1973bounds}.}.
    Writing $\omega^u_{BQ}$ and $\nu^u_{B\widehat B}$ for the conditional states given
    $U=u$, and $p_u=\Pr_\omega\{U=u\}=\Pr_\nu\{U=u\}$, we conclude that
    \begin{equation}\label{eq:conditional_quantum_data_processing}
        \begin{aligned}
            I(B;\widehat B\mid U)_\nu
            &=\sum_{u}p_u\,I(B;\widehat B)_{\nu^u}\\
            &\leq\sum_{u}p_u\,I(B;Q)_{\omega^u}\\
            &=I(B;Q\mid U)_\omega.
        \end{aligned}
    \end{equation}
    The result follows by combining these inequalities.
\end{proof}

We also adapt the chain rule for mutual information.

\begin{lemma}\label{lem:quantum_chain_rule}
    Let $x\in\bits^n$, let $T$ be uniform on $\{1,\ldots,n\}$, and define
    $X_j=x_{T+j}$ using the cyclic convention. Let $\rho_1\ldots \rho_n$ be density matrices on a $D$-dimensional quantum register $Q$, and consider a state of the form
    \begin{equation*}
        \omega = \omega_{X_0^kQ}
        =\frac1n\sum_{t=1}^n
          |x_t\cdots x_{t+k}\rangle\!\langle x_t\cdots x_{t+k}|
          \otimes\rho_t.
    \end{equation*}
    Then, for every $k\geq0$,
    \begin{equation*}
        \sum_{j=0}^k I(X_j;Q\mid X_0^{j-1})_\omega
        =I(X_0^k;Q)_\omega
        \leq S(\omega_Q)
        \leq\log D.
    \end{equation*}
\end{lemma}

\begin{proof}
    Consider a classical-quantum state of the form
    \begin{equation*}
        \omega_{ZQ}
        =\sum_z p_z|z\rangle\!\langle z|\otimes\omega_Q^z,
        \qquad
        \omega_Q=\sum_z p_z\omega_Q^z.
    \end{equation*}
    Then, its entropy can be written as
    \begin{equation*}
        S(\omega_{ZQ})=H(Z)_\omega+\sum_zp_zS(\omega_Q^z),   
    \end{equation*}
    and thus the mutual information is
    \begin{equation}\label{eq:mutual_inf_and_entropy}
        I(Z;Q)_\omega=S(\omega_Q)-\sum_zp_zS(\omega_Q^z).
    \end{equation}
    From now on, we use $S(Q\mid Z)_\omega=\sum_zp_zS(\omega_Q^z)$ whenever $Z$ is a classical random variable.

    Write
    $p(w)=\Pr\{X_0^{j-1}=w\}$,
    $p(b\mid w)=\Pr\{X_j=b\mid X_0^{j-1}=w\}$, and
    let $\omega^w_{X_jQ}$ be the conditional state given
    $X_0^{j-1}=w$ and
    $\omega_Q^{w,b}$ be the conditional state of $Q$ given
    $X_0^{j-1}=w$ and $X_j=b$. Then, applying Eq.~\eqref{eq:mutual_inf_and_entropy} for each $\omega^w$ we obtain the following:
    \begin{align*}
        I(X_j;Q\mid X_0^{j-1})_\omega
        &=\sum_w p(w)\,I(X_j;Q)_{\omega^w}\\
        &=\sum_w p(w)\left(
            S(\omega_Q^w)
            -\sum_{b\in\bits}p(b\mid w)S(\omega_Q^{w,b})
          \right)\\
        &=\sum_w p(w)S(\omega_Q^w)
          -\sum_{w,b}\Pr\{X_0^{j-1}=w,X_j=b\}
            S(\omega_Q^{w,b})\\
        &=S(Q\mid X_0^{j-1})_\omega
          -S(Q\mid X_0^j)_\omega.
    \end{align*}
    When summing over $j$, the terms telescope, and we get
    \begin{align*}
        \sum_{j=0}^k I(X_j;Q\mid X_0^{j-1})_\omega
        &=\sum_{j=0}^k\left(
            S(Q\mid X_0^{j-1})_\omega
            -S(Q\mid X_0^j)_\omega
          \right)\\
        &=S(\omega_Q)-S(Q\mid X_0^k)_\omega =I(X_0^k;Q)_\omega.
    \end{align*}
    Finally, we have $I(X_0^k;Q)_\omega\leq S(\omega_Q)$, and this last expression can be bounded by $\log D$ because $\omega_Q$ is a
    $D$-dimensional state.
\end{proof}

We can now reproduce the argument used for probabilistic automata. Fix
$\quantumAutomata\in\mathbb Q_D$ and run it on the periodic extension of
$x\in\bits^n$.
For every $t\geq1$, let $\rho_t$ be its averaged memory state immediately
before predicting $x_t$, and let $\ell_t(\quantumAutomata,x)$ be its
probability of error at that step. Choose $T$ uniformly on $\{1,\ldots,n\}$, put $X_j=x_{T+j}$, and let $Q$
denote the register holding the quantum memory. For every $m\geq0$,
define the classical-quantum state
\begin{equation*}
    \omega_{X_0^mQ}
    =\frac1n\sum_{t=1}^n
      |x_t\cdots x_{t+m}\rangle\!\langle x_t\cdots x_{t+m}|
      \otimes\rho_t.
\end{equation*}

We introduce a lemma in the same spirit as
Lemmas~\ref{lem:empirical_risk_probabilistic}
and~\ref{lem:counter_window_risk}.

\begin{lemma}\label{lem:quantum_delayed_memory}
    For every $j\geq0$ with $j \leq m$ define
    \begin{equation*}
        r_{\quantumAutomata,j}(x)
        =\qRisk(X_j\mid X_0^{j-1},Q)_\omega.
    \end{equation*}
    Then
    \begin{equation*}
        r_{\quantumAutomata,j}(x)
        \leq
        \misses_{\quantumAutomata}(x)+\frac{j}{n}.
    \end{equation*}
\end{lemma}

\begin{proof}
    Let $F_0,F_1$ be the POVM from
    Eq.~\eqref{eq:effective_prediction_povm}. For a word
    $w=b_0\cdots b_{j-1}$, define
    \begin{equation*}
        \Psi_w=\Psi_{b_{j-1}}\circ\cdots\circ\Psi_{b_0},
    \end{equation*}
    with $\Psi_\lambda = \operatorname{id}$.
    Since $\Psi_w$ is a quantum channel, we have
    $\Psi_w^*(F_c)\succeq0$ and
    \begin{equation*}
        \Psi_w^*(F_0)+\Psi_w^*(F_1)
        =\Psi_w^*(I)=I.
    \end{equation*}
    Thus $(\Psi_w^*(F_0),\Psi_w^*(F_1))$ is a valid binary POVM
    depending only on $w$. The defining identity of the adjoint gives,
    for every state $\rho$ and every $c\in\bits$,
    \begin{equation*}
        \Tr\bigl(\Psi_w^*(F_c)\rho\bigr)
        =\Tr\bigl(F_c\Psi_w(\rho)\bigr).
    \end{equation*}

    Conditional on $X_0^{j-1}=w$, we may use the binary POVM
    $(\Psi_w^*(F_0),\Psi_w^*(F_1))$ in the optimization defining
    $r_{\quantumAutomata,j}(x)$. For each $t$, the recursion
    \eqref{eq:quantum_average_recursion} gives
    \begin{equation*}
        \Psi_{x_t^{t+j-1}}(\rho_t)=\rho_{t+j}.
    \end{equation*}
    Therefore, bounding the infimum by the error of this feasible
    rule, we obtain
    \begin{align*}
        r_{\quantumAutomata,j}(x)
        &\leq \frac1n\sum_{t=1}^n
        \Tr\bigl(
            F_{1-x_{t+j}}\Psi_{x_t^{t+j-1}}(\rho_t)
        \bigr)\\
        &=\frac1n\sum_{t=1}^n
        \Tr\bigl(F_{1-x_{t+j}}\rho_{t+j}\bigr)\\
        &=\frac1n\sum_{t=1}^n\ell_{t+j}(\quantumAutomata,x).
    \end{align*}
    The result follows by shifting this sum as we did in the proof
    of Lemma~\ref{lem:empirical_risk_probabilistic}.
\end{proof}

Finally, we prove an analogue of Proposition~\ref{prop:fixed_g_bound} for quantum automata.

\begin{proposition}\label{prop:fixed_quantum_bound}
    For every $D,n\geq1$, every $k\geq0$, every $x\in\bits^n$, and every
    $\quantumAutomata\in\mathbb Q_D$,
    \begin{equation*}
        \pi^{\markovStrategyName}_k(x)
        \leq
        \misses_{\quantumAutomata}(x)
        +\sqrt{\frac{\log D}{2(k+1)}}
        +\frac{k}{2n}.
    \end{equation*}
\end{proposition}

\begin{proof}
    Take $m=k$ in the state $\omega=\omega_{X_0^kQ}$ defined above, so that
    Lemmas~\ref{lem:quantum_chain_rule} and~\ref{lem:quantum_delayed_memory} both
    apply for every $0\leq j\leq k$.
    Monotonicity gives $\pi^{\markovStrategyName}_k(x)\leq\pi^{\markovStrategyName}_j(x)$
    for $j\leq k$. Combining this with Lemma~\ref{lem:quantum_delayed_memory}, we obtain
    \begin{align*}
        \pi^{\markovStrategyName}_k(x)-\misses_{\quantumAutomata}(x)
        &\leq\frac1{k+1}\sum_{j=0}^k
        \bigl(\pi^{\markovStrategyName}_j(x)-r_{\quantumAutomata,j}(x)\bigr)
        +\frac1{k+1}\sum_{j=0}^k\frac{j}{n}\\
        &\leq\frac1{k+1}\sum_{j=0}^k
        \sqrt{\frac12 I(X_j;Q\mid X_0^{j-1})_\omega}
        +\frac{k}{2n}\\
        &\leq\sqrt{\frac1{2(k+1)}\sum_{j=0}^k I(X_j;Q\mid X_0^{j-1})_\omega}
        +\frac{k}{2n}\\
        &\leq\sqrt{\frac{\log D}{2(k+1)}}+\frac{k}{2n}.
    \end{align*}
    The second inequality uses Lemma~\ref{lem:empirical_risk_identities} and
    Lemma~\ref{lem:quantum_risk_information}. The third is Jensen's inequality, and the last one is
    Lemma~\ref{lem:quantum_chain_rule}.
\end{proof}

We obtain the following corollary.

\begin{corollary}\label{cor:quantum_feder_extension}
    For every $D,n\geq1$, every $k\geq0$, and every $x\in\bits^n$,
    \begin{equation*}
        \pi^{\markovStrategyName}_k(x)
        \leq
        \pi^{\quantumStrategyName}_D(x)
        +\sqrt{\frac{\log D}{2(k+1)}}
        +\frac{k}{2n}.
    \end{equation*}
\end{corollary}

\begin{proof}
    Proposition~\ref{prop:fixed_quantum_bound} holds for every
    $\quantumAutomata\in\mathbb Q_D$, and its two correction terms do not depend on the chosen predictor.
    Taking the infimum over $\quantumAutomata$ therefore replaces
    $\misses_{\quantumAutomata}(x)$ by $\pi^{\quantumStrategyName}_D(x)$ and proves the corollary.
\end{proof}

Using this inequality we obtain the main result: quantum automata cannot predict sequences better than Markov predictors.

\begin{theorem}\label{thm:theta_equals_mu}
    For every $X\in\bits^\omega$,
    \begin{equation*}
        \pi^{\quantumStrategyName}(X)=\pi^{\markovStrategyName}(X).
    \end{equation*}
\end{theorem}

\begin{proof}
    Every deterministic finite-state predictor can be simulated by a finite-dimensional quantum predictor, by encoding classical states as orthogonal basis states. 
    Hence,
    $$
        \pi^{\quantumStrategyName}(X)
        \leq \pi^{\finiteStateStrategyName}(X)
 = \pi^{\markovStrategyName}(X).
    $$

    For the converse, fix $D\geq1$ and $k\geq 0$. Applying Corollary~\ref{cor:quantum_feder_extension} to $X_1^n$ and taking the limsup as $n\to\infty$, we get
    $$
        \pi_k^{\markovStrategyName}(X)
        \leq \pi_D^{\quantumStrategyName}(X)
        +\sqrt{\frac{\log D}{2(k+1)}}.
    $$
Letting $k\to\infty$ gives $\pi^{\markovStrategyName}(X)\leq\pi_D^{\quantumStrategyName}(X)$. Since this holds for every $D\geq 1$, we obtain $\pi^{\markovStrategyName}(X)\leq \pi^{\quantumStrategyName}(X)$, completing the proof.
\end{proof}

To the best of our knowledge, this is the first result showing that quantum automata are no better than classical automata at prediction games.

\section{Automata with a stack}\label{section:stack_automata}

The arguments in the previous sections rely on the fact that the part of the
memory relevant to the next $k$ predictions has sublinear information content
in $k$. Intuitively, this fails for a stack: after $k$ steps the automaton may have modified up to $k$
symbols in the stack, giving $|\Gamma|^{\Theta(k)}$ possible memory states, where $\Gamma$
is the alphabet used by the automaton to write on the stack. Thus, our proof technique fails for this model.

With this in mind, we formalize the notion of a pushdown
predictor (i.e., a predictor with a stack) and prove that these predictors are stronger
than Markov predictors. Namely, there exists a sequence for which a
pushdown predictor is better than all Markov predictors. Such a result is
similar to the separation between finite-state and pushdown compression
obtained by Carton and Perifel~\cite{carton2024deterministic}. 

A \emph{pushdown predictor} with $S$ states, where $S\geq1$, is a
deterministic automaton
\[
  P=(\Gamma,\bot,g,f),
\]
where $\Gamma$ is a finite stack alphabet, $\bot\in\Gamma$ is a special symbol
used to represent the bottom of the stack, and
\[
  g:\states{S}\times\Gamma\times\{0,1\}\longrightarrow
    \states{S}\times\Gamma^*,
  \qquad
  f:\states{S}\times\Gamma\longrightarrow\{0,1\}
\]
are its transition and prediction maps, respectively. The set of control
states is $\states{S}$, and the automaton begins in state $1$ with only
the $\bot$ symbol on the stack. Before reading each input bit,
the function $f$ is used to decide the next prediction.
After reading the bit, it applies $g$, replacing the top stack symbol by the
word returned by $g$.
Only the top stack symbol may be inspected at each step, and the transition map must
preserve a unique bottom symbol $\bot$ at the bottom of the stack. In particular,
the predictor \emph{pushes} a symbol $b$ by replacing the top symbol $\gamma$ with
$\gamma b$, so that $b$ becomes the new top, and \emph{pops} by replacing $\gamma$
with the empty word.

As in the previous sections, we may define
\[
  \overline\pi^{\stackAutomataStrategyName}(X)
  =\inf_{P\in\allStackAutomata}\limsup_{n\to\infty}
       \misses_P(X_1^n),
\]
where $\allStackAutomata$ denotes the set of pushdown predictors with any finite
number of control states and any finite stack alphabet, and
$\misses_P(x)$ is the normalized number of prediction errors that the
predictor makes when trying to predict $x$.

The next result shows that this family of predictors is stronger than Markov predictors.
\begin{theorem}\label{thm:stack_separation}
There exists a sequence $Y\in\bits^\omega$ such that
\[
  \pi^{\markovStrategyName}(Y)=\frac14,
  \qquad
  \overline\pi^{\stackAutomataStrategyName}(Y)\leq\frac18.
\]
\end{theorem}

\begin{proof}[Sketch of the proof]
Let $X=u_1u_2\cdots$ be a normal binary sequence, where each word satisfies
$|u_i|=i+2$. Write $\widetilde w$ for the reversal of $w$, and define
\[
  f(a_1\cdots a_m)=a_1 0a_2 0\cdots 0a_m1,
  \qquad
  Y=f(u_1)\widetilde{f(u_1)}f(u_2)\widetilde{f(u_2)}\cdots.
\]
The function $f$ inserts a zero between consecutive bits and a $1$
at the end. The final $1$ of $f(u_i)$ and the initial $1$ of $\widetilde{f(u_i)}$ will be used as markers.

We first consider Markov predictors. It is easy to prove that the sequence
$Z=u_1\widetilde{u_1}u_2\widetilde{u_2}\cdots$ is normal, and thus that the Markov
predictability of $Z$ is $1/2$. The sequence $Y$ is obtained from $Z$ by
interleaving the symbols of $Z$, which occupy the \emph{data} positions, with
\emph{padding} positions that all carry a $0$, except for the two markers of each
block pair. Data and padding positions alternate, so a window of length $q$ ending
immediately before a data position has the shape $b_10b_20\cdots b_r0$, with
$r\approx q/2$ and $b_1,\ldots,b_r$ the data symbols preceding it. 
A Markov predictor can therefore read off its window whether the next position is a padding position (with high certainty), where predicting $0$ is correct. On a data position, the window reveals only the $r$ preceding symbols of $Z$, and hence, by normality, this leaves the predictor with error frequency $1/2$ in these positions. Since exactly half of the positions are data positions, the Markov predictability of $Y$ is $1/4$.

We now describe the pushdown predictor. While reading $f(u_i)$, it
alternates between data and padding states, predicts every padding bit as $0$,
and pushes each data bit (while predicting $0$ for these positions). When the
automaton reads a $1$ in a padding state, it identifies the midpoint between
$f(u_i)$ and $\widetilde{f(u_i)}$. It then predicts the second marker as $1$, and
thereafter it predicts each data bit using the matching top
symbol (popping it from the stack), while it predicts $0$
at padding positions. When the top stack symbol is $\bot$, the machine
predicts and reads the next bit as in the initial state since the new
sequence $f(u_{i+1})$ is about to start.

When reading $f(u_i)\widetilde{f(u_i)}$, the automaton makes an incorrect
prediction at every $1$ from $f(u_i)$, while it predicts the reversed half $\widetilde{f(u_i)}$
correctly. Thus, the error frequency converges to $1/8$.
The complete proof is given in the Appendix.
\end{proof}

Note that the upper bound is witnessed by a \emph{single} fixed pushdown predictor,
so it also holds for the prefixwise variant of the definition, which is smaller
in general. In this instance, then, the failure of our proof strategy is not an artifact of the
technique: the computational model under consideration is indeed \textit{stronger}
than deterministic automata for this prediction task.

\section{Conclusion}\label{section:conclusion}

In this paper, we extended the techniques of Feder et al.~\cite{feder2002universal} to prove that many extensions of deterministic automata are no better at the prediction game than Markov predictors (i.e., predictors that only depend on the last $k$ bits for some fixed $k$). In particular, we showed that probabilistic automata, finite-dimensional quantum automata, and automata with counters all have the same power when trying to minimize the frequency of prediction errors while traversing an infinite sequence.

To prove this, the key step consists of relating the error frequency of the optimal predictor in each class to the amount of memory that the model can access over a window of fixed length $k$. Then, a computational model achieves performance comparable to the $k$th-order Markov predictors whenever this information can be bounded as $o(k)$. In the case of probabilistic and quantum automata, this information is $O(1)$, while in the case of automata with counters it is $O(\log (k))$.

For stack automata, a simple computation shows that the amount of information they contain can grow as $\Omega(k)$, and therefore this argument fails. However, we show that this model is indeed stronger than Markov predictors, suggesting that the proof technique might be \textit{sharp}: whenever a model is as strong as the Markov model it detects it, and it fails precisely when the computational model is strictly stronger.

Our information-theoretic approach also suggests possible extensions to other computational models, such as probabilistic counter automata, counter automata with comparisons between counters, or hybrid models combining finite-dimensional quantum memory with classical counters. The key question in each case is whether the information needed to simulate the predictor over a window of length $k$ grows sublinearly with $k$. Establishing such bounds could lead to further equivalence results using essentially the same techniques.

An interesting line of future research consists in extending these arguments to the gambling or compression framework, in which similar results were already known~\cite{becher2015normality,bienvenu2026characterizing,bienvenu2025agafonov,carton2024deterministic,lechine2024agafonov}, although they were not obtained with a unified argument such as ours. Moreover, to the best of our knowledge, we provide the first result showing that quantum automata are no better than deterministic automata at some prediction task.  

\textbf{AI Disclosure}. The core ideas from this paper were developed by the authors at the beginning of 2026. ChatGPT 5.6 and 6 were used intensively to proofread the paper, as well as to improve the structure and formalization of the finite-dimensional quantum automata model in Section~\ref{section:quantum_predictors}. Furthermore, the technical components of the proof of Proposition~\ref{prop:overline_rho_and_rho} were obtained by ChatGPT 5.6 (although the central idea sketched in the main text is simple and was given to the LLM by the authors).

\bibliographystyle{plain}
\bibliography{biblio}

\appendix
\section*{Appendix}

\begin{proof}[Proof of Proposition~\ref{prop:overline_version_is_different}]
    We will construct a sequence $X$ such that
    $\overline\pi^{\finiteStateStrategyName}(X)=\overline\pi^{\markovStrategyName}(X)=1$.

    Let $\{\mathcal{A}_i\}_{i\geq1}$ be an enumeration of all deterministic
    finite-state automata in which each one appears infinitely often, and
    pick a strictly increasing sequence $\{n_i\}_{i\geq1}$ of integers
    such that $n_1=0$ and $n_i/n_{i+1}\to0$. We construct $X$ in steps. At step $i$
    we construct the bits in positions $n_i+1,\ldots,n_{i+1}$. Once the
    preceding bits have been defined, we pick the next symbol by simulating
    $\mathcal{A}_i$ from its initial state on the entire prefix already
    constructed and taking the opposite bit to the one predicted by
    $\mathcal{A}_i$. Repeating this $n_{i+1}-n_i$ times defines the block.

    By construction, $\mathcal{A}_i$ fails to predict $X$ from $n_i+1$ to
    $n_{i+1}$. Fix any deterministic finite-state strategy $\mathcal{A}$, and let
    $i_1<i_2<\cdots$ be the infinitely many indices with
    $\mathcal{A}_{i_\ell}=\mathcal{A}$. At the \emph{end} of each corresponding
    block,
    \begin{equation*}
        \misses_{\mathcal{A}}(X_1^{n_{i_\ell+1}})
        \geq \frac{n_{i_\ell+1}-n_{i_\ell}}{n_{i_\ell+1}}
        =1-\frac{n_{i_\ell}}{n_{i_\ell+1}}\longrightarrow1.
    \end{equation*}
    Since this holds for every $\mathcal{A}$, we conclude that
    $\limsup_n\misses_{\mathcal{A}}(X_1^n)=1$ and
    $\overline\pi^{\finiteStateStrategyName}(X)=1$.
    Since every order-$k$ Markov strategy has a deterministic finite-state
    implementation, we also conclude that $\overline\pi^{\markovStrategyName}(X)=1$.

    Meanwhile, on every finite prefix of length $n$ one of the two constant predictors makes
    at most $n/2$ mistakes. Hence
    $\pi^{\finiteStateStrategyName}(X)=\pi^{\markovStrategyName}(X)\leq1/2$.
\end{proof}

\begin{proof}[Proof of Proposition~\ref{prop:overline_rho_and_rho}]
    Fix an integer $k\geq0$, set $K=k+1$ and $\eta=\frac{1}{2K}$,
    and consider the finite grid $G = \left\{
            0,\eta,2\eta,\ldots,1
        \right\}$. The strategy $\mathcal{P}_k$ stores, for each context \(w\in\{0,1\}^k\), a number $q_w\in G$, which ``represents'' the belief of the automaton that the bit following the context $w$ is a $1$.
    Initially, $q_w=\frac{1}{2}$ for every $w\in\{0,1\}^k$.
    The strategy also stores the most recent $k$ input symbols.
    During the first $k$ rounds it predicts $0$ and $1$ with equal probability
    and leaves all $q_w$ unchanged. Once the current context contains a full length-$k$ sequence $w$ it predicts $1$ with probability $q_w$ and $0$ with
    probability $1-q_w$.
    
    At step $t>k$, after the true bit \(b=x_t\) is revealed, the value associated with
    the current context is updated according to
    \begin{equation*}
        q_w
        \longleftarrow
        \Pi_{[0,1]}
        \bigl(q_w-\eta(1-2b)\bigr),
    \end{equation*}
    where $\Pi_{[0,1]}$ denotes projection onto $[0,1]$ (given by $\Pi_{[0,1]}(a)=\max\{0,\min\{a,1\}\}$). We use this projection
    simply to truncate $q_w$ to the range $[0,1]$. All other
    values $q_v$, with $v\neq w$, remain unchanged. The stored context
    is also shifted by one input symbol.
    
    The number of states required to
    implement this strategy is bounded by
    \[
        S_k=\bigl(2^{k+1}-1\bigr)
        \bigl(2K+1\bigr)^{2^k}
        =
        \bigl(2^{k+1}-1\bigr)
        (2k+3)^{2^k}.
    \]
    The first factor counts the states required to keep track of up to $k$
    previous input symbols (including
    the shorter suffixes during the first $k$ rounds). The second one counts
    the states required to keep track of the values $q_w$ for each length-$k$
    string $w$. 
    
    In the rest of the proof we will show that this automaton performs well at predicting any sequence. More precisely, its performance is close to that of the best order-$k$ Markov predictor.
    
    For \(b\in\{0,1\}\) and \(q\in[0,1]\), define
    \[
        \ell_b(q)
        = b+(1-2b)q =
        \begin{cases}
            q,     & b=0,\\
            1-q,   & b=1.
        \end{cases}
    \]
    This represents the loss incurred for predicting
    $1$ with probability \(q\) when the true bit is \(b\). Now, fix $n\geq k$ and a context \(w\in\{0,1\}^k\), and consider the occurrences of \(w\)
    among the non-wrapping positions \(t=k+1,\ldots,n\). Let $b_{w,1},\ldots,b_{w,m_w}$
    be the bits following these occurrences, and
    let \(q_{w,r}\) be the stored value after its first $r-1$ occurrences,
    for $1\leq r\leq m_w+1$. In particular, $q_{w,1}=1/2$. Put
    \[
        g_{w,r}=1-2b_{w,r}
    \]
    to denote the opposite of the direction in which the automaton must correct its prediction (if $b_{w,r}=1$ this suggests that we should update the prediction in context $w$ towards $1$, and thus this expression is $-1$). Then, the update rule can be written as
    \[
        q_{w,r+1}
        =
        \Pi_{[0,1]}
        \bigl(q_{w,r}-\eta g_{w,r}\bigr),
    \]
    where the step size $\eta$ ensures that the updates of $q_w$ are small.
    
    Let \(q\in[0,1]\) be arbitrary. We have
    \begin{align*}
        (q_{w,r+1}-q)^2
        &=\bigl(\Pi_{[0,1]}(q_{w,r} - \eta g_{w,r}) - q\bigr)^2\\
        &\leq
        (q_{w,r}-\eta g_{w,r}-q)^2\\
        &=
        (q_{w,r}-q)^2
        -
        2\eta g_{w,r}(q_{w,r}-q)
        +
        \eta^2,
    \end{align*}
    where we used the fact that $g_{w,r}^2=1$. Rearranging gives
    \begin{equation}
        g_{w,r}(q_{w,r}-q)
        \leq
        \frac{
            (q_{w,r}-q)^2-(q_{w,r+1}-q)^2
        }{2\eta}
        +
        \frac{\eta}{2}.
        \label{eq:one_step_regret}
    \end{equation}
    Note also that the left-hand side is exactly the excess loss incurred by predicting with $q_{w,r}$ instead of with the fixed value $q$. Namely,
    \[
        \ell_{b_{w,r}}(q_{w,r})
        -
        \ell_{b_{w,r}}(q)
        =
        g_{w,r}(q_{w,r}-q).
    \]
    When summing Eq.~\eqref{eq:one_step_regret} over
    \(r=1,\ldots,m_w\) the squared terms telescope, and we obtain
    \begin{equation}
        \sum_{r=1}^{m_w}
        \ell_{b_{w,r}}(q_{w,r})
        -
        \ell_{b_{w,r}}(q)
        \leq
        \frac{(q_{w,1}-q)^2}{2\eta}
        +
        \frac{\eta m_w}{2},
        \label{eq:context_regret_general}
    \end{equation}
    where we dropped the negative term $-(q_{w,m_w+1}-q)^2$.
    
    Choose \(q=q_w^\star\in\{0,1\}\) to be the best prediction
    after context \(w\). If
    \[
        N_x^\circ(wb)
        =
        \left|
            \left\{
                k+1\leq t\leq n:
                x_{t-k}^{t-1}=w,\ x_t=b
            \right\}
        \right|,
    \]
    then
    \[
        \sum_{r=1}^{m_w}
        \ell_{b_{w,r}}(q_w^\star)
        =
        \min\{
            N_x^\circ(w0),
            N_x^\circ(w1)
        \}.
    \]
    Moreover, \(q_{w,1}=1/2\), and hence $(q_{w,1}-q_w^\star)^2=\frac14$. Using $\eta=1/(2(k+1))$, Eq.~\eqref{eq:context_regret_general} becomes
    \begin{equation}
        \sum_{r=1}^{m_w}
        \ell_{b_{w,r}}(q_{w,r})
        \leq
        \min\{
            N_x^\circ(w0),
            N_x^\circ(w1)
        \}
        +
        \frac{k+1}{4}
        +
        \frac{m_w}{4(k+1)}.
        \label{eq:context_regret_final}
    \end{equation}
    
    Let
    \[
        L_k^\circ(x)
        =
        \min_{M\in\allMarkovStrategies_k}
        \sum_{t=k+1}^n
        \mathbf 1
        \left\{
            M(x_{t-k}^{t-1})\neq x_t
        \right\}
    \]
    be the optimal length-\(k\) Markov loss on the non-wrapping positions.
    Clearly
    \[
        L_k^\circ(x)
        =
        \sum_{w\in\{0,1\}^k}
        \min\{
            N_x^\circ(w0),
            N_x^\circ(w1)
        \}.
    \]
    Thus, summing Eq.~\eqref{eq:context_regret_final} over all \(2^k\) contexts and noting that $\sum_{w\in\{0,1\}^k}m_w=n-k$ gives
    \begin{equation}
        \sum_{t=k+1}^n
        \Pr\{\widehat X_t\neq x_t\}
        \leq
        L_k^\circ(x)
        +
        \frac{2^k(k+1)}{4}
        +
        \frac{n-k}{4(k+1)}.
        \label{eq:summed_context_regret}
    \end{equation}
    
    Let \(M^\star\) be a strategy attaining the cyclic optimum
    \(\pi^{\markovStrategyName}_k(x)\). Its errors on the positions \(k+1,\ldots,n\) are no
    more numerous than its total cyclic errors, and hence
    \begin{equation}
        L_k^\circ(x)
        \leq
        n\pi^{\markovStrategyName}_k(x).
        \label{eq:interior_vs_cyclic}
    \end{equation}
    The first \(k\) fair predictions contribute exactly \(k/2\) expected
    errors. Combining Eqs.~\eqref{eq:summed_context_regret} and~\eqref{eq:interior_vs_cyclic}, we obtain
    \begin{align*}
        n\misses_{\mathcal{P}_k}(x)
        &\leq
        n\pi^{\markovStrategyName}_k(x)
        +
        \frac{k}{2}
        +
        \frac{2^k(k+1)}{4}
        +
        \frac{n-k}{4(k+1)}.
    \end{align*}
    Dividing by \(n\) and using
    \[
        \frac{n-k}{4(k+1)n}
        \leq
        \frac{1}{4(k+1)}
    \]
    we conclude that
    \begin{align*}
        \misses_{\mathcal{P}_k}(x) \leq \pi^{\markovStrategyName}_{k}(x) + \frac{k}{2n} + \frac{2^k(k+1)}{4n} + \frac{1}{4(k+1)}.
    \end{align*}
    This proves Eq.~\eqref{eq:finite_state_learning_bound}.

    To prove the main result, let $X\in\bits^\omega$ be an arbitrary infinite sequence. For each $k$, $\mathcal{P}_k$ has at most $S_k$
    states and is independent of the prefix length $n$. Therefore
    \begin{align*}
        \overline\pi^{\probFiniteStateStrategyName}(X)
        &\leq\overline\pi_{S_k}^{\probFiniteStateStrategyName}(X)\\
        &\leq \limsup_{n\to\infty}\misses_{\mathcal{P}_k}(X_1^n)\\
        &\leq \pi^{\markovStrategyName}_k(X)+\frac{1}{4(k+1)}.
    \end{align*}
    Taking the limit as $k$ tends to infinity, we see that
    $\overline\pi^{\probFiniteStateStrategyName}(X)
    \leq\pi^{\markovStrategyName}(X)$, which equals $\pi^{\probFiniteStateStrategyName}(X)$ due to Theorem~\ref{thm:rho_equals_mu}. The reverse inequality $\overline\pi^{\probFiniteStateStrategyName}(X) \geq \pi^{\probFiniteStateStrategyName}(X)$ was established
    before Proposition~\ref{prop:overline_version_is_different}, completing the
    proof.
\end{proof}

\phantomsection\label{app:stack_separation}
\begin{proof}[Proof of Theorem~\ref{thm:stack_separation}]
Let $X=u_1u_2\cdots$ be a normal binary sequence, where each word satisfies
$|u_i|=i+2$. Write $\widetilde w$ for the reversal of $w$, and $|w|_1$ for its
number of ones. Define
\[
  f(a_1\cdots a_m)=a_1 0a_2 0\cdots 0a_m1,
  \qquad
  Y=f(u_1)\widetilde{f(u_1)}f(u_2)\widetilde{f(u_2)}\cdots.
\]
Specifically, $f$ inserts a zero between each pair of consecutive bits, and a 1
at the end. The final $1$ of $f(u_i)$ and the initial $1$ of $\widetilde{f(u_i)}$ are
markers. The $i$-th \emph{block pair} $f(u_i)\widetilde{f(u_i)}$ has length
$4|u_i|$.

We first consider Markov predictors. Note that the sequence
$Z=u_1\widetilde{u_1}u_2\widetilde{u_2}\cdots$ is normal. Indeed, let
$L_n=\sum_{i=1}^n|u_i|=\Theta(n^2)$, and let $C_w(v)$ count the occurrences
of $v$ entirely contained in $w$. For each fixed word $v$ of length $r$,
\[
  C_{Z_1^{2L_n}}(v)
  =C_{X_1^{L_n}}(v)+C_{X_1^{L_n}}(\widetilde v)+O(rn),
\]
because the occurrences of $v$ inside a block $u_i$ (resp.\ $\widetilde{u_i}$) of $Z$
are the occurrences of $v$ (resp.\ of $\widetilde v$) inside $u_i$, while at most
$r-1$ occurrences cross each of the $O(n)$ block boundaries involved. Normality of
$X$ and $rn=o(L_n)$ therefore give
\[
  \frac{C_{Z_1^{2L_n}}(v)}{2L_n}\longrightarrow 2^{-r}.
\]
For $2L_n\leq N<2L_{n+1}$, the difference between the occurrence counts
at $N$ and $2L_n$ is at most $N-2L_n\leq 2|u_{n+1}|=O(n)$.
Since this is $o(L_n)$ and $N/(2L_n)\to1$, the same limit holds at every prefix
length $N$.

We now prove the lower bound for Markov predictors. Instead of analyzing
$Y$, we will consider the sequence obtained by replacing the two markers
of each block pair by zeros. This gives
\[
  \widehat Y=h(u_1)\widetilde{h(u_1)}h(u_2)\widetilde{h(u_2)}\cdots,
  \qquad h(a_1\cdots a_m)=a_1 0a_2 0\cdots a_m0.
\]
The number of changed positions up to $4L_n$ is $2n$. Thus the changed positions have density zero and do not affect the error frequency of the Markov predictors. For the same reason we can ignore predictions that cross a boundary: after fixing a window length $q$, the predictions involving windows that cross a boundary have density zero.

Separate the positions of $\widehat Y$ into \emph{data positions},
containing a symbol of $Z$, and \emph{padding positions} coming from the
function $h$. Every padding position carries a $0$, reading the data positions in
increasing order yields $Z$, and exactly half of the first $4L_n$ positions are data
positions.

Fix a context $c\in\{0,1\}^q$ and put $r=\lfloor q/2\rfloor$.
A context just before a data position (away from the boundaries just
excluded) has the form
\[
  c=b_1 0b_2 0\cdots b_r0 \quad\text{if }q=2r,
  \qquad
  c=0b_1 0b_2 0\cdots b_r0 \quad\text{if }q=2r+1,
\]
where $b_1\cdots b_r$ are the $r$ data symbols preceding it. We call such a word a
\emph{data context}. Distinct $b_1\cdots b_r$ give distinct data contexts, so there
are exactly $2^r$ of them.

Once the windows crossing a boundary are discarded, such a window is determined by
the consecutive symbols of $Z$ that it carries at its data positions, together with
the information of whether its last position is a data or a padding position. Using
this and the normality of $Z$, it can be proven that all the limiting frequencies
used below exist. In particular, for every $w\in\{0,1\}^{q+1}$ the quantity
\[
  \nu(w)=\lim_{N\to\infty}\frac1N
    \bigl|\{1\leq t\leq N:\widehat Y_{t-q}^{t}=w\}\bigr|
\]
is well defined, and we work with these frequencies from now on.

For each data context $c$ and each $a\in\{0,1\}$, the corresponding data
positions correspond to the occurrences of $b_1\cdots b_ra$ in $Z$. By normality of
$Z$, and since half of the positions of $\widehat Y$ are data positions, their
frequency relative to all positions of $\widehat Y$ is
\[
  d_c=\frac12\,2^{-(r+1)}=2^{-(r+2)},
\]
independently of $a$. Meanwhile, whenever the context $c$ happens just before a padding position the next bit is surely a $0$. If we let $p_c$ denote the frequency at which the pattern $c$ happens just before a padding position, it holds that
\[
  \nu(c0)=d_c+p_c,
  \qquad
  \nu(c1)=d_c.
\]
If $c$ is not a data context, then no data position is preceded by $c$ and hence
$\nu(c1)=0$.
Therefore, $0$ is an optimal
prediction after every context $c$, and $\min\{\nu(c0),\nu(c1)\}$ equals $d_c$ for a
data context and $0$ otherwise. Finally, it can be seen that the optimal
$q$-th order Markov miss rate is
\[
  \pi_q^{\markovStrategyName}(\widehat Y)
  =\sum_{c\in\{0,1\}^q}\min\{\nu(c0),\nu(c1)\}
  =2^r\,2^{-(r+2)}=\frac14.
\]
Since this holds for every fixed $q$, we conclude that
$\pi^{\markovStrategyName}(Y)=1/4$.

We now describe the pushdown predictor. It uses the stack symbols
$\bot,0,1$ and begins in a ``data state''. While reading $f(u_i)$, it
alternates between data and padding states, predicts every padding bit as
$0$, and pushes each data bit. It also predicts $0$ at data positions.
When the automaton reads a $1$ in a padding state, it identifies the
midpoint between $f(u_i)$ and $\widetilde{f(u_i)}$ and enters a separate mode: first, it predicts the second marker as $1$, and then it starts to predict each data bit
using the matching top symbol (while popping it). At the same time, it predicts $0$ at padding positions. When the top stack symbol is
$\bot$, the machine predicts and reads the next bit as in the initial
state, since the new sequence $f(u_{i+1})$ is about to start.

When reading the subsequence $f(u_i)\widetilde{f(u_i)}$, the automaton
makes an incorrect prediction at every data bit in $f(u_i)$ equal to $1$ and at
the first marker. All the other bits are predicted correctly, and thus, the number of errors when
the first $n$ block pairs have been processed is exactly
\[
  E_n=\sum_{i=1}^n\bigl(|u_i|_1+1\bigr)
      =\frac{L_n}{2}+o(L_n)+n,
\]
where we use the normality of $X$. After normalization
by the total length $4L_n$, we obtain $E_n/(4L_n)\to1/8$ as $n\to \infty$.
For the intermediate steps when $4L_n\leq N<4L_{n+1}$ the number of additional errors is at most
$N-4L_n\leq4|u_{n+1}|=O(n)=o(L_n)$, and we still have convergence to $1/8$. Thus we conclude that
$\overline\pi^{\stackAutomataStrategyName}(Y)\leq1/8$.
\end{proof}

\end{document}